\documentclass[
reprint, 
 amsmath,amssymb,
 aps, physrev,
]{revtex4-2}

\usepackage{graphicx}
\usepackage{dcolumn}
\usepackage{bm}
\usepackage{hyperref}

\usepackage{siunitx}
\usepackage{xcolor}
\hypersetup{
    colorlinks=true,
    linkcolor=red,       
    citecolor=blue,      
    urlcolor=magenta     
}

\begin{document}

\preprint{APS/123-QED}

\title{\textbf{Enhanced target normal sheath acceleration of protons with tailored pre-ionized long-scale foams at sub-picosecond, high-energy lasers} 
}%

\author{Olga N. Rosmej}
\affiliation{GSI Helmholtzzentrum für Schwerionenforschung, Darmstadt, Germany}
\affiliation{Institute for Applied Physics (IAP), Goethe University Frankfurt, Frankfurt am Main, Germany}
\affiliation{Helmholtz Forschungsakademie Hessen für FAIR, Frankfurt am Main, Germany}

\author{Parysatis Tavana}
\email{Corresponding author: p.tavana@gsi.de}
\affiliation{GSI Helmholtzzentrum für Schwerionenforschung, Darmstadt, Germany}
\affiliation{Institute of Optics and Quantum Electronics (IOQ), Friedrich Schiller University Jena, Jena, Germany}
\affiliation{Institute for Applied Physics (IAP), Goethe University Frankfurt, Frankfurt am Main, Germany}

\author{Mikhail Gyrdymov}
\affiliation{GSI Helmholtzzentrum für Schwerionenforschung, Darmstadt, Germany}
\affiliation{Institute for Applied Physics (IAP), Goethe University Frankfurt, Frankfurt am Main, Germany}

\author{Nikolai Bukharskii}
\affiliation{P. N. Lebedev Physical Institute (LPI), Russian Academy of Sciences, Moscow, Russia}

\author{Jakub Cikhardt}
\affiliation{Faculty of Electrical Engineering, Czech Technical University in Prague, Prague, Czechia}

\author{Sero Zähter}
\affiliation{Focused Energy GmbH, Darmstadt, Germany}

\author{Natalya G. Borisenko}
\affiliation{P. N. Lebedev Physical Institute (LPI), Russian Academy of Sciences, Moscow, Russia}

\author{Philipp Korneev}
\affiliation{P. N. Lebedev Physical Institute (LPI), Russian Academy of Sciences, Moscow, Russia}

\author{Vyacheslav Popov}
\affiliation{Joint Institute for High Temperatures, Russian Academy of Sciences, Moscow, Russia}

\author{Alexander Pukhov}
\affiliation{Heinrich Heine University Düsseldorf, Düsseldorf, Germany}

\author{Xiaofei F. Shen}
\affiliation{Heinrich Heine University Düsseldorf, Düsseldorf, Germany}
\affiliation{Center for Applied Physics and Technology, HEDPS and State Key Laboratory of Nuclear Physics and Technology, School of Physics, Peking University, Beijing 100871, China}

\author{Marc M. Günther}
\affiliation{VARIORADIANT GbR, 36037 Fulda, Germany}

\author{Zhuo Pan}
\affiliation{School of Physics, Peking University, State Key Laboratory of Nuclear Physics and Technology, Beijing 100871, China}

\author{Wenjun J. Ma}
\affiliation{School of Physics, Peking University, State Key Laboratory of Nuclear Physics and Technology, Beijing 100871, China}

\author{Kevin Ambrogioni}
\affiliation{Dipartimento di Energia, Politecnico di Milano, Milan, Italy}

\author{Francesco Mirani}
\affiliation{Dipartimento di Energia, Politecnico di Milano, Milan, Italy}

\author{Alessandro Maffini}
\affiliation{Dipartimento di Energia, Politecnico di Milano, Milan, Italy}

\author{Maria Sole Galli De Magistris}
\affiliation{Dipartimento di Energia, Politecnico di Milano, Milan, Italy}

\author{Matteo Passoni}
\affiliation{Dipartimento di Energia, Politecnico di Milano, Milan, Italy}

\author{Nikolay E. Andreev}
\affiliation{Joint Institute for High Temperatures, Russian Academy of Sciences, Moscow, Russia}
\affiliation{Moscow Institute of Physics and Technology, Dolgoprudny, Moscow Region, Russia}

\date{\today}

\begin{abstract}
In experiments at the high-energy sub-picosecond laser PHELIX
(\(10^{19}\,\mathrm{W\,cm^{-2}}\), \(0.75\,\mathrm{ps}\)), we observed
enhanced target normal sheath acceleration (TNSA) of protons using a
double-layer target (DLT) scheme that utilizes direct laser acceleration
(DLA) in a long-scale foam layer pre-ionized by an additional controlled
nanosecond pulse. Compared with bare-foil shots, the proton cutoff energy
increased from \(\approx 20\) to \(\approx 35\,\mathrm{MeV}\), and the
laser-to-proton conversion efficiency increased by a factor of two for
protons above \(7\,\mathrm{MeV}\) and by a factor of six for protons above
\(15\,\mathrm{MeV}\).

In contrast to conventional DLTs used at ultra-high laser contrast, the
proposed scheme tolerates low contrast and irregular focal spots, making
it relevant to petawatt-class, kilojoule laser facilities, while allowing
the plasma density profile to be tailored to the laser parameters.

The effect was observed with both polymer and carbon-nanotube foams of
near-critical density and sub-millimeter thickness. With the optimized
nanosecond pulse, the shot-to-shot reproducibility was \(75\)--\(85\%\).
The effect was cross-checked by magnetic spectrometry, radiochromic films,
and nuclear activation.

Three-dimensional particle-in-cell simulations show that a high-current,
directed beam of super-ponderomotive DLA electrons, confined by
self-generated channel fields in the long-scale near-critical-density
(NCD) plasma, reaches the foil rear with a Debye length exceeding the
proton-layer thickness and forms a plateau-like accelerating sheath
field. This flattens the proton spectrum and increases the cutoff energy,
as observed experimentally. Thicker NCD layers produce similar DLA
electron spectra but much lower proton energies. The enhancement
requires the relativistic laser channel to reach the foil. This provides
a design rule for selecting the foam thickness and the parameters of the
nanosecond pulse in accordance with the characteristics of the
relativistic laser pulse.

\end{abstract}

\maketitle


\section{Introduction}
Pulsed, high-intensity proton beams are essential tools in high-energy-density (HED) physics, where they are utilized to generate warm dense matter (WDM) \cite{Ping.2010,BaillyGrandvaux.2025} and serve as high-resolution, time-resolved diagnostics for mapping transient electric and magnetic fields in laser-produced plasmas \cite{Romagnani.2008,Schaeffer.2023,Kochetkov.2022}. These beams are also fundamental to inertial confinement fusion (ICF) schemes, specifically those utilizing the direct-drive approach \cite{Atzeni.2004,Fernandez.2014,Ditmire.2023}. In the field of nuclear astrophysics, laser-accelerated protons offer a promising route for producing high-flux neutron sources, which are critical for studying multi-neutron capture processes in heavy-element nucleosynthesis \cite{Pomerantz.2014,Chen.2019,Gunther.2022}.

Numerous experimental and theoretical studies have been dedicated to enhancing the conversion efficiency of laser energy into proton kinetic energy and extending the proton cut-off energy. A widely used approach is target normal sheath acceleration (TNSA) \cite{Mora.1979, Hatchett.2000, Mora.2003, Passoni.2008} which operates robustly across a broad range of relativistic laser pulse durations, from the femtosecond to the picosecond regime. Given fixed laser parameters, the conversion efficiency and maximum ion energy can be significantly enhanced through the manipulation of the target geometry and material composition.

Double-layer targets (DLTs), in which a near-critical-density (NCD) layer is placed in front of a thin foil, have been shown to enhance ion acceleration with femtosecond, high-contrast lasers~\cite{Passoni.2014, Passoni.2016, Prencipe.2021, Bin.2018, Ma.2019}, but the physics behind the enhancement differs between implementations. Cluster-assembled carbon foams ($4$--$16\,\mu\mathrm{m}$, slightly overcritical) deposited on $1.5\,\mu\mathrm{m}$ Al foils doubled the proton cutoff energy through enhanced absorption at randomly oriented overdense aggregates; superponderomotive electrons were not observed, and the thinnest foam performed best~\cite{Prencipe.2021}. With few-micrometer carbon-nanotube foams (CNF) at $\approx 0.5\,n_c$ on $20\,\mathrm{nm}$ diamond-like carbon (DLC) foils, superponderomotive electrons generated by direct laser acceleration (DLA) raised the hot-electron temperature from $3.8$ to $\approx 8\,\mathrm{MeV}$ and the proton cut-off energy from $12$ to $29\,\mathrm{MeV}$, whereas relativistic self-focusing was negligible for these layer thicknesses~\cite{Bin.2018}. In several tens of micrometers thick, slightly underdense CNF layers, a cascaded scheme was identified, in which radiation pressure first ejects carbon ions from a nanometer DLC foil and a sheath field driven by the DLA electron flow then accelerates them to $48\,\mathrm{MeV/u}$; with micrometer-thick foils this gain was lost~\cite{Ma.2019}. Common to all these schemes are femtosecond pulses, plasma-mirror contrast, as-deposited layers no thicker than tens of micrometers and, in~\cite{Bin.2018, Ma.2019}, nanometer-thin foils, while theoretical models of NCD DLTs in this regime assume immobile ions and a short self-focusing length~\cite{Pukhov.1999,Pazzaglia.2020,Maffini.2023}. None of these conditions holds at kilojoule-class, sub-picosecond facilities.

Beyond the TNSA-based regimes, alternative proton acceleration mechanisms include radiation pressure acceleration (RPA)~\cite{Esirkepov.2004, Macchi.2009, Shen.2017} and acceleration during the onset of relativistic transparency, such as the breakout afterburner (BOA) mechanism~\cite{Yin.2011}.These concepts typically require ultra-relativistic laser pulses, ultra-high temporal contrast, and nanometer-thin target foils for successful realization. Under these highly specialized conditions, proton cut-off energies approaching 150 MeV have been demonstrated experimentally~\cite{Ziegler.2024}.

For laser systems in the kilojoule and petawatt range, TNSA remains the most robust acceleration mechanism, as it works efficiently at moderate relativistic intensities and does not require very high laser contrast. This significantly reduces the demands on target fabrication, while simultaneously necessitating new target concepts that differ from those described above.

Different from the strategy followed by laser facilities with ultra-high intensity, kJ-class (sub-)PW lasers with a high f-number focusing optics can exploit pre-plasma generated by additional controlled pulse or by amplified spontaneous emission (ASE). Within such a long-scale pre-plasma, the relativistic pulse undergoes self-focusing, generating an electron fraction with an effective temperature significantly exceeding the ponderomotive one~\cite{Pukhov.1999}. This enhanced electron heating directly translates to an increase in both the cut-off energy and the total yield of the accelerated protons~\cite{Pukhov.2003}.

This phenomenon was demonstrated in experiments conducted with the kJ-class petawatt laser, PETAL~\cite{Raffestin.2021}. Despite a relatively modest laser intensity and a low nanosecond contrast, an unexpectedly high proton cut-off energy of 50 MeV was achieved. In the same shot, super-ponderomotive electrons with effective temperatures of 8 MeV (ten times higher than the ponderomotive temperature) were measured. 
In contrast to the findings in~\cite{Raffestin.2021}, where pre-plasma caused by low ASE played a positive role, experiments at the Vulcan laser, conducted with high temporal contrast and ultra-high intensity, revealed no inherent advantages of polymer foams over standard Mylar foils~\cite{Willingale.2009}. The lack of enhancement in this experiment can be attributed to the fact that under high temporal contrast, polymer foams (in contrast to CNF) remained their micro-structure, which was locally (solid fibers) over-dense for the laser pulse to penetrate deep inside the foam. 

This suggests that a controlled level of foam pre-heat and pre-expansion can effectively optimize the acceleration process.
In this work, performed at the high-energy, \(200\,\mathrm{TW}\)
sub-picosecond PHELIX laser, we demonstrated a new, robust double-layer
target (DLT) scheme that uses direct laser acceleration (DLA) in a
long-scale plasma formed by pre-ionizing a foam layer with a controlled
nanosecond pulse.

In experiments with foam--foil targets at PHELIX, the enhancement of
target normal sheath acceleration (TNSA) by DLA electrons was first
observed using \((p,n)\) nuclear reactions~\cite{Gunther.2022} and was
subsequently confirmed by direct measurements of the proton beam. A
high-current, directed beam of DLA electrons with a very high effective
temperature was generated by the interaction of a sub-picosecond laser
pulse at \(10^{19}\,\mathrm{W\,cm^{-2}}\) with a long-scale near-critical-density
(NCD) plasma. The plasma was formed by irradiating CHO foams with an
initial mass density of \(2\,\mathrm{mg\,cm^{-3}}\) and, during the 2023
campaign, CNF foams with initial mass densities of
\(1.5\text{--}3\,\mathrm{mg\,cm^{-3}}\). The foams had initial thicknesses
of \(400\text{--}450\,\mu\mathrm{m}\) and were irradiated by a
well-controlled nanosecond pulse ahead of the main relativistic pulse.
A \(10\,\mu\mathrm{m}\)-thick Au foil served as the backing layer in
the foam--foil targets and as a standalone target in the control shots.

This investigation is relevant to (sub-)petawatt, kilojoule-class laser
systems operating at moderately relativistic intensities, with low
temporal contrast and non-ideal focal spot energy distributions.

\section{Results}
\subsection{Experimental results}

In the experiment performed at the PHELIX laser at GSI Darmstadt~\cite{Bagnoud.2010,Major.2024}, an s-polarized, \(750 \pm 250\,\mathrm{fs}\) long laser pulse was focused on target using a \(150\,\mathrm{cm}\) off-axis parabolic mirror with an aperture ratio of \(f/5\), ensuring Rayleigh lengths of several hundred \(\mu\mathrm{m}\). A controlled nanosecond pulse with an intensity of \(10^{13}\text{--}10^{14}\,\mathrm{W/cm^2}\) and a duration of \(3\,\mathrm{ns}\) was focused onto the target by the same parabolic mirror used for the main pulse, in order to convert foam into NCD plasma.

\begin{figure*}
\centering
\includegraphics[width=\textwidth]{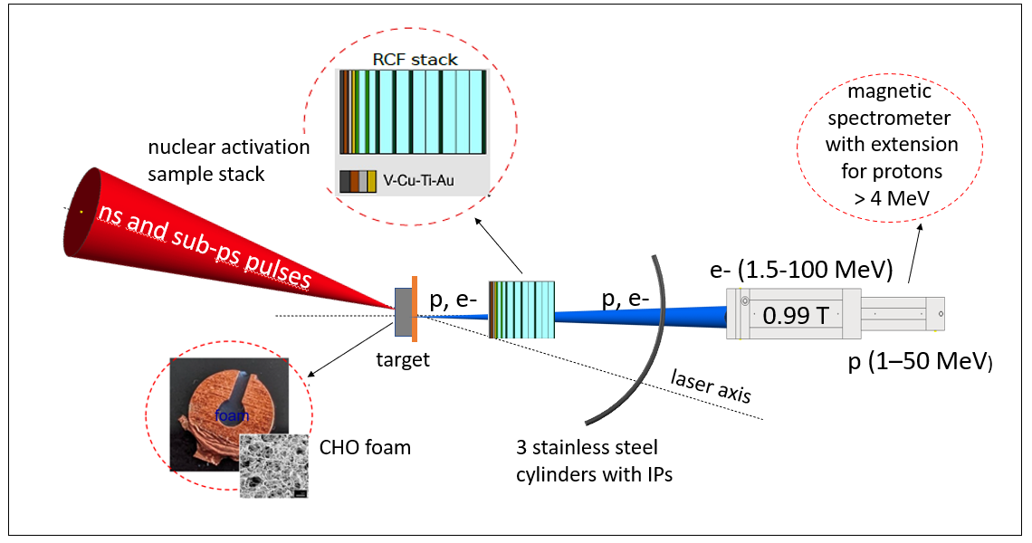}
\caption{\label{fig:1}
Schematic of the experimental setup. The nanosecond and sub-picosecond laser pulses were focused by the same off-axis parabola onto a target rotated by $-10^{\circ}$ relative to the laser axis. Polymer foams with a density of $2~\mathrm{mg/cm^3}$ and thicknesses of $400$--$800~\mu\mathrm{m}$, as well as $400~\mu\mathrm{m}$-thick carbon-nanotube foams, were used as targets. Both types of foam were backed by a foil. Inset shows a view of CHO-foam inside the Cu-washer and the sub-\(\mu\mathrm{m}\) foam structure. Proton energy and angular distribution was measured using a stack of radiochromic films (RCF) in combination with nuclear activation foils (V, Cu, Ti, Au); a \(0.99\,\mathrm{T}\) magnetic spectrometer charged with imaging plates (IP) as detectors was placed at \(-10^\circ\) to the laser axis to measure a local electron and proton spectrum \(\mathrm{MeV^{-1}\,sr^{-1}}\); the cylinder diagnostic, which consists of three stainless semi-cylinders charged with IPs, was used to determine the angular distribution of the DLA-electrons with \(E>3.5\,\mathrm{MeV}\) and \(7.5\,\mathrm{MeV}\).
}
\end{figure*}

The size of the laser focal spot, measured for each shot, was on average \(15\pm1\,\mu\mathrm{m}\) (FWHM) and contained up to \(30\%\) of the \(50\text{--}60\,\mathrm{J}\) energy incident on target. The resulting intensity of the main pulse reached approximately \(10^{19}\,\mathrm{W/cm^2}\), while the intensity of the ns pulse was around \(10^{13}\,\mathrm{W/cm^2}\). During laser alignment, the optimal focus was initially set on the rear
surface of the Au foil and subsequently shifted toward the \(f/5\)
off-axis parabolic mirror by the thickness of the foam. Owing to the
large Rayleigh length of approximately \(480\,\mu\mathrm{m}\), high
longitudinal positioning accuracy of the focal spot was not critical
to the result. The target normal was tilted by \(-10^\circ\) relative to the laser axis to prevent laser back-reflections. Fig.~\ref{fig:1} shows a schematic diagram of the experimental setup, including the positions of the diagnostic systems and the foam target. A stack of radiochromic films (RCF), positioned \(5\text{--}8\,\mathrm{cm}\) from the target, was used to characterize the energy and angular distributions of protons. A central hole in the RCF stack allowed electrons to pass through it unimpeded. To monitor proton-induced nuclear activation, a secondary stack of \(25\,\mu\mathrm{m}\)-thick foils, comprising V, Cu, Ti, and Au, was placed directly in front of the RCFs. This configuration enabled the detection of protons with energies above \(6.7\,\mathrm{MeV}\).

The angular distribution of relativistic electrons for energy thresholds \(>3.5\,\mathrm{MeV}\) and \(>7.5\,\mathrm{MeV}\) was characterized using a cylindrical diagnostic array, which comprised three \(3\,\mathrm{mm}\)-thick stainless steel half-cylinders equipped with imaging plates (IP). In each cylinder, at the height of the target, there was a horizontal slit \(4\,\mathrm{mm}\) wide for the passage of electrons and ions. Complementing this, a \(0.99\,\mathrm{T}\) magnetic spectrometer, also utilizing IPs as detectors, was positioned at a distance of \(40\,\mathrm{cm}\) from the target at an angle of \(-10^\circ\) relative to the laser axis. An additional spectrometer extension was utilized to measure the proton spectrum for energies exceeding \(4\,\mathrm{MeV}\). Situated behind both the RCF stack and the cylindrical array, this spectrometer measured the local energy distribution of accelerated particles.

The targets consisted of either polymer (CHO) foams with a volume density of \(2\,\mathrm{mg/cm^3}\) and thicknesses ranging from \(400\) to \(800\,\mu\mathrm{m}\) (beam-time 2021), or CNFs with densities of \(1.5\text{--}3\,\mathrm{mg/cm^3}\) and a thickness of \(400\,\mu\mathrm{m}\) (2023). In all cases, the foams were supported by a \(10\,\mu\mathrm{m}\)-thick Au backing foil. Figure~\ref{fig:1} (inset) illustrates a representative polymer foam grown within a copper ring, alongside its microstructure as detailed in~\cite{Borisenko.2007,Khalenkov.2006}. The nanometer-scale fine structure of the CNF is described in~\cite{Ma.2007,Shou.2023}.

A near-critical density plasma was generated through the interaction of a controlled nanosecond (ns) pulse with these low-density foams by triggering a supersonic ionization wave~\cite{Guskov.2011,Guskov.2024,Rosmej.2025}. The subsequent interaction of the PHELIX relativistic main pulse with this pre-formed plasma led to the generation of super-ponderomotive electrons via the DLA mechanism~\cite{Rosmej.2025,Pugachev.2016,Pugachev.2019,Rosmej.2019,Rosmej.2020}.

The intensity and temporal profile of the heating ns-pulse, as well as the delay relative to the relativistic pulse, were tailored to the specific foam morphology. For the polymer foams (sub-micron pore size, \(30\text{--}40\,\mathrm{nm}\) fiber thickness), we utilized a \(3\,\mathrm{ns}\) full width at half maximum (FWHM) rectangular pulse at \(10^{13}\,\mathrm{W/cm^2}\). For the CNF having a nano-scale structure, a triangular pulse of the same peak intensity with a \(1.5\,\mathrm{ns}\) FWHM was employed.

The interaction of the ns-pulse with the foam layer led to heating and ionization of the solid fibers, triggering their expansion into the evacuated pores. The duration required for the structured matter to transform into a homogeneous plasma (the homogenization time) is a function of the laser wavelength, intensity, and foam properties~\cite{Guskov.2011,Shou.2023}. Once the plasma reaches the global critical electron density, the laser pulse can propagate deeper into the layer.

By the arrival of the relativistic pulse, following a \(3\,\mathrm{ns}\) delay for CHO and \(1.5\,\mathrm{ns}\) for CNF, the plasma profile comprises two distinct regions: an expanding sub-critical plasma directly heated by the ns-pulse, and an NCD region pre-heated to several eV by hot plasma X-rays~\cite{Rosmej.2025}. Upon arrival, the picosecond pre-pulse of the relativistic beam further heats the entire volume to a temperature of \(\sim 1\,\mathrm{keV}\), ensuring complete ionization through electron-electron collisions and optical field ionization. Previous studies~\cite{Rosmej.2025} have demonstrated that electrons gain the majority of their energy via direct laser acceleration within the sharp density up-ramp located between the expanding exponential profile and the shock region and throughout the NCD region.

\begin{figure*}
\centering
\includegraphics[width=\textwidth]{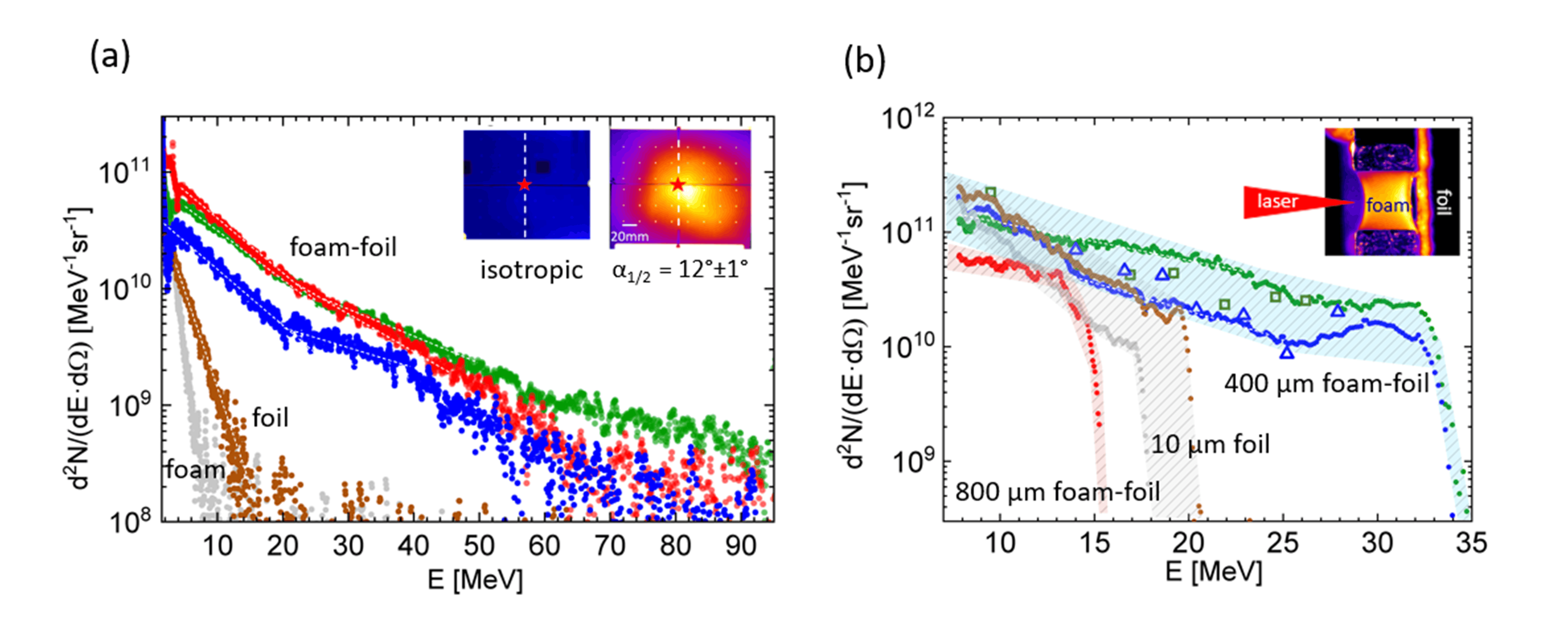}
\caption{\label{fig:2}
Electron (a) and proton (b) spectra recorded with a \(0.99\,\mathrm{T}\) magnetic spectrometer at \(-10^\circ\) to the laser axis (\(0^\circ\) to the target normal) in shots at approximately \(10^{19}\,\mathrm{W/cm^2}\) intensity and \(55\pm2\,\mathrm{J}\) energy on a \(10\,\mu\mathrm{m}\) Au foil at high laser contrast (grey and brown) and on pre-ionized CHO and CNF foams backed with Au foil: \(450\,\mu\mathrm{m}\) CHO (green), \(800\,\mu\mathrm{m}\) CHO (red), and \(400\,\mu\mathrm{m}\) CNF (blue). Foams were pre-heated by a ns-pulse of \(\sim10^{13}\,\mathrm{W/cm^2}\) intensity and \(3\,\mathrm{ns}\) duration (FWHM) in case of CHO-foam and \(1.5\,\mathrm{ns}\) duration (FWHM) in case of CNF with \(3\,\mathrm{ns}\) and \(1.5\,\mathrm{ns}\) delay between the rising edges of ns and sub-ps pulses correspondently. The insets in the electron energy spectra display the angular distribution of electrons in laser shots on foil (isotropic) and foam-foil (directed beam). Open triangles (CNF-foam+foil) and open squares (CHO-foam+foil) on the proton spectra (b) denote proton signals measured using radiochromic films (RCF) and recorded in the immediate vicinity of the target normal, for the purpose of comparison with results from the magnetic spectrometer. The inset to the proton spectra shows a side view of the ``foam-foil'' (CHO) target; the foam itself is visible through a slit in the copper ring retaining the foam layer.
}
\end{figure*}

Figure~\ref{fig:2}(a) shows the electron energy distribution measured using a \(0.99\,\mathrm{T}\) magnetic spectrometer. The targets were bare \(10\,\mu\mathrm{m}\)-thick gold foils (grey and brown curves) and various polymer foams pre-ionized by a nanosecond pulse: \(450\,\mu\mathrm{m}\)-thick (green) and \(800\,\mu\mathrm{m}\)-thick (red) CHO foams, as well as a \(400\,\mu\mathrm{m}\)-thick carbon nanotubes foam (CNF) (blue). All foam layers were supported by \(10\,\mu\mathrm{m}\)-thick gold foils (hereinafter referred to as foam-foil targets).

The electron spectra resulting from the laser interaction with the bare foils and foam at high laser contrast are well-characterized by an exponential distribution with an effective temperature \(T_{\mathrm{eff}}=1.3\text{--}1.5\,\mathrm{MeV}\). In contrast, the foam-foil configuration, where foam is converted to NCD plasma, yields a two-temperature distribution with \(T_{\mathrm{eff}}^{(1)}=7.8\,(\pm 0.5)\,\mathrm{MeV}\text{--}9.3\,(\pm 0.3)\,\mathrm{MeV}\) for electrons with energies between \(1.5\) and \(20\,\mathrm{MeV}\) and \(T_{\mathrm{eff}}^{(2)}=15.5\,(\pm 0.75)\,\mathrm{MeV}\text{--}18.9\,(\pm 0.7)\,\mathrm{MeV}\) for electrons \(>20\,\mathrm{MeV}\). Analysis of the electron angular distribution reveals a transition from an isotropic distribution in the bare-foil case to a collimated beam with \(12\pm1^\circ\) half opening angle in case of the pre-ionized foam-foil target (see insets in Fig.~\ref{fig:2}(a)). For electron energies exceeding \(1.5\,\mathrm{MeV}\), the on-axis electron fluence is estimated at \(\sim 8 \times 10^{9}\,\mathrm{sr^{-1}}\) (\(1.3\,\mathrm{nC\cdot sr^{-1}}\)) for the bare foil, while for the foam-foil target, this value increases nearly 100-fold to \(\sim 9 \times 10^{11}\,\mathrm{sr^{-1}}\) (\(140\,\mathrm{nC\cdot sr^{-1}}\)).

Protons with energies \(>6.7\,\mathrm{MeV}\) were measured with the same static magnet as electrons, but with an additional extension part. A stack of three imaging plates (IP) of the BAS-TR type was used to filter out the ion signal. For the same purpose, the first IP was covered with a \(10\,\mu\mathrm{m}\)-thick Al filter. The local absolute number of protons and electrons was derived from the photo-stimulated luminescence (PSL) signal of the IPs, utilizing calibration curves from~\cite{Bonnet.2013}.

Figure~\ref{fig:2}(b) illustrates the local proton energy distribution \(dN/dE/d\Omega\) measured along the target normal; the data points are color-coded to correspond to the electron spectra presented in Fig.~\ref{fig:2}(a). To cross-validate the magnetic spectrometer results, proton signals measured using the RCF-stack were analyzed in close proximity to the target normal and are superimposed as open triangles (CNF-foam+foil) and open squares (CHO-foam+foil). The inset in Fig.~\ref{fig:2}(b) provides a side-view schematic of the CHO foam-foil target set-up. It should be noted that the CHO foams were mechanically stacked onto the foil, whereas the CNF layers were grown directly on the foil surface. The high degree of correlation between the two independent diagnostic methods confirms the reliability of the measured spectral distributions.

The first evident distinction between protons generated from bare-foil and foam-foil targets is a 1.5-fold increase in the proton cut-off energy in the latter case. A second significant difference is observed in the proton energy distribution: the foam-foil target produces a notably flatter spectral slope between \(7\) and \(20\,\mathrm{MeV}\), which can be described by an exponential function with \(T_{\mathrm{eff}}=13\,\mathrm{MeV}\), while the bare-foil spectrum exhibits a steeper exponential decay with a \(T_{\mathrm{eff}}=4.7\,\mathrm{MeV}\).

At the same time, the shot involving a pre-ionized \(800\,\mu\mathrm{m}\) thick foam layer on top of foil heated by the similar ns-pulse, revealed a different trend, resulting in a lower cut-off energy of \(15\,\mathrm{MeV}\) compared to the bare-foil. The underlying mechanisms for this performance degradation will be discussed in the sub-section ``Optimized thickness of the NCD foam layer for enhanced TNSA''.

\begin{figure*}
\centering
\includegraphics[width=\textwidth]{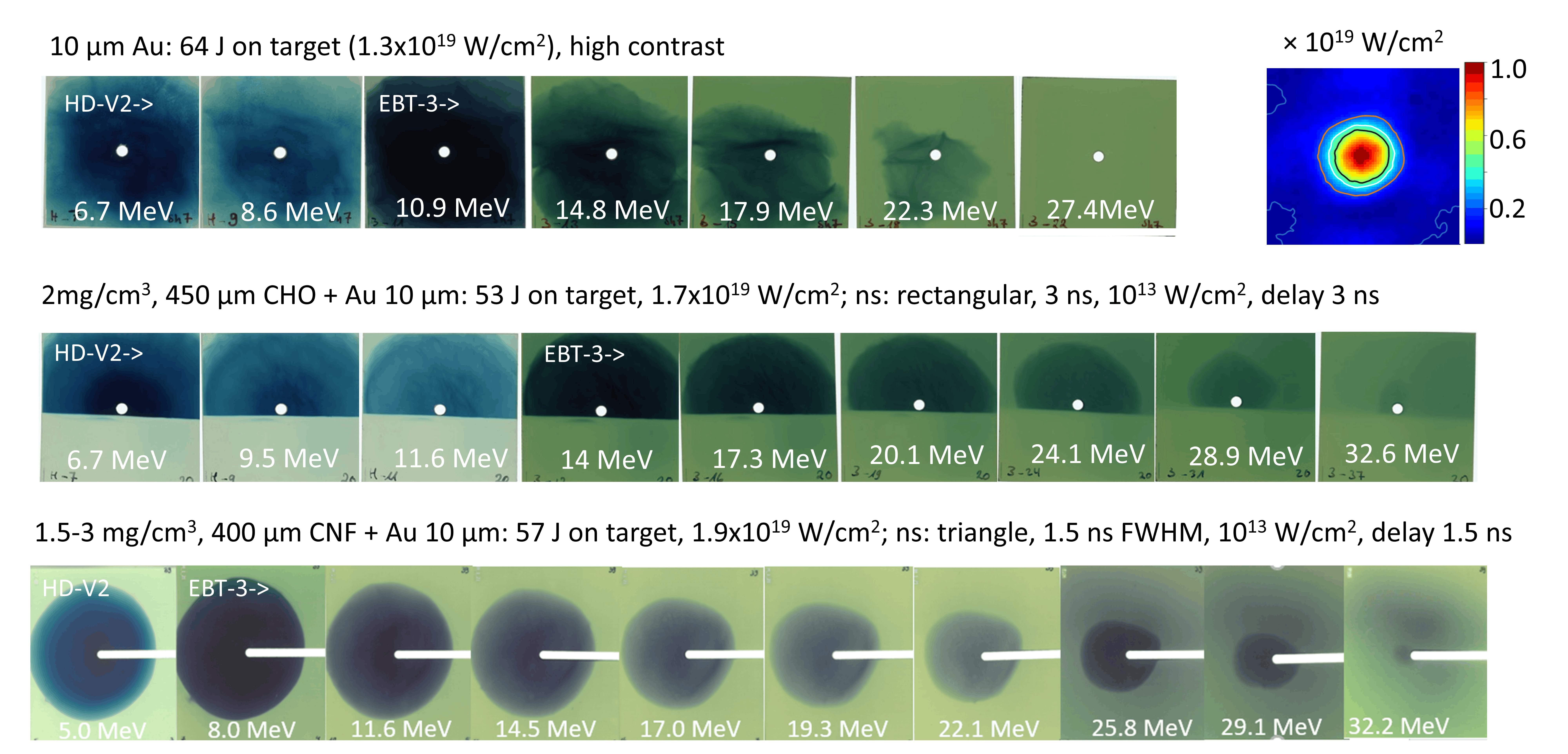}
\caption{\label{fig:3}
Proton energy and angular distribution detected by means of HD-V2 and EBT-3 radiochromic films in laser shots on \(10\,\mu\mathrm{m}\) Au foil (first image row) and on a foam-foil target pre-ionized by a ns-pulse: (second row--CHO, third row--CNF). The RCF stacks were placed at a distance of \(5\,\mathrm{cm}\) (in 2021) and \(8\,\mathrm{cm}\) (in 2023) from the target. In shots on CHO foam, half of the front of the RCF stack was covered with a \(25\,\mu\mathrm{m}\) thick Cu foil. On the right side, the color bars show the laser intensity distribution at the focal spot, normalized to \(10^{19}\,\mathrm{W/cm^2}\). The RCF images of proton beams obtained during the irradiation of CHO and CNF foam-foil targets correspond to the same laser shots, with a laser energy on target of \(55\pm2\,\mathrm{J}\), as the local proton spectra (green and blue curves) presented in Fig.~\ref{fig:2}(b). For the laser shot on the bare foil (first row), the laser energy incident on the target was \(15\%\) higher compared to the shots on the foil targets from Fig.~\ref{fig:2}(b).
}
\end{figure*}

Figure~\ref{fig:3} presents the proton signals recorded using HD-V2 and EBT-3 RCFs for the various target configurations.

The first row of Fig.~\ref{fig:3} displays the energy- and angular-dependent RCF images of the proton beam produced by the interaction of the PHELIX pulse with a \(10\,\mu\mathrm{m}\) Au foil. The second row presents the proton signals generated from an Au-foil coated with a CHO foam (\(2\,\mathrm{mg/cm^3}\) density, \(450\,\mu\mathrm{m}\) initial thickness) that was converted into plasma by a ns pulse forerunning the main relativistic pulse with \(3\,\mathrm{ns}\) delay between two pulses. In this specific shot, the RCF stack was partially shielded by a Cu plate for neutron production experiments. During the 2023 campaign, shots utilizing CNF of \(1.5\text{--}3\,\mathrm{mg/cm^3}\) volume density and \(400\,\mu\mathrm{m}\) thickness grown on \(10\)-\(\mu\mathrm{m}\)-thick Au-foils successfully reproduced the 2021 results (Fig.~\ref{fig:3}, third row). The RCF images of proton beams obtained from the irradiation of CHO and CNF foam-foil targets (Fig.~\ref{fig:3}) correspond to the same laser shots as the local proton spectra (green and blue curves) presented in Fig.~\ref{fig:2}(b). This spatial-spectral correlation confirms that the observed enhancement in cut-off energy is a macroscopic feature of the entire beam profile rather than a localized anomaly.

The proton beam generated in the foam-foil case exhibits clearly defined boundaries and a homogeneous dose distribution, both of which are highly advantageous for applications such as proton radiography and the probing of plasma fields. This spatial quality is comparable to results obtained in the interaction of ultra-intense, short laser pulses with nanosphere dielectric targets~\cite{Margarone.2015}. At the same time, in these experiments, operating at laser intensities from \(5\times10^{19}\,\mathrm{W/cm^2}\) up to \(7\times10^{20}\,\mathrm{W/cm^2}\), no plateau in the proton energy distribution was observed.

\begin{figure}
\centering
\includegraphics[width=0.5\textwidth]{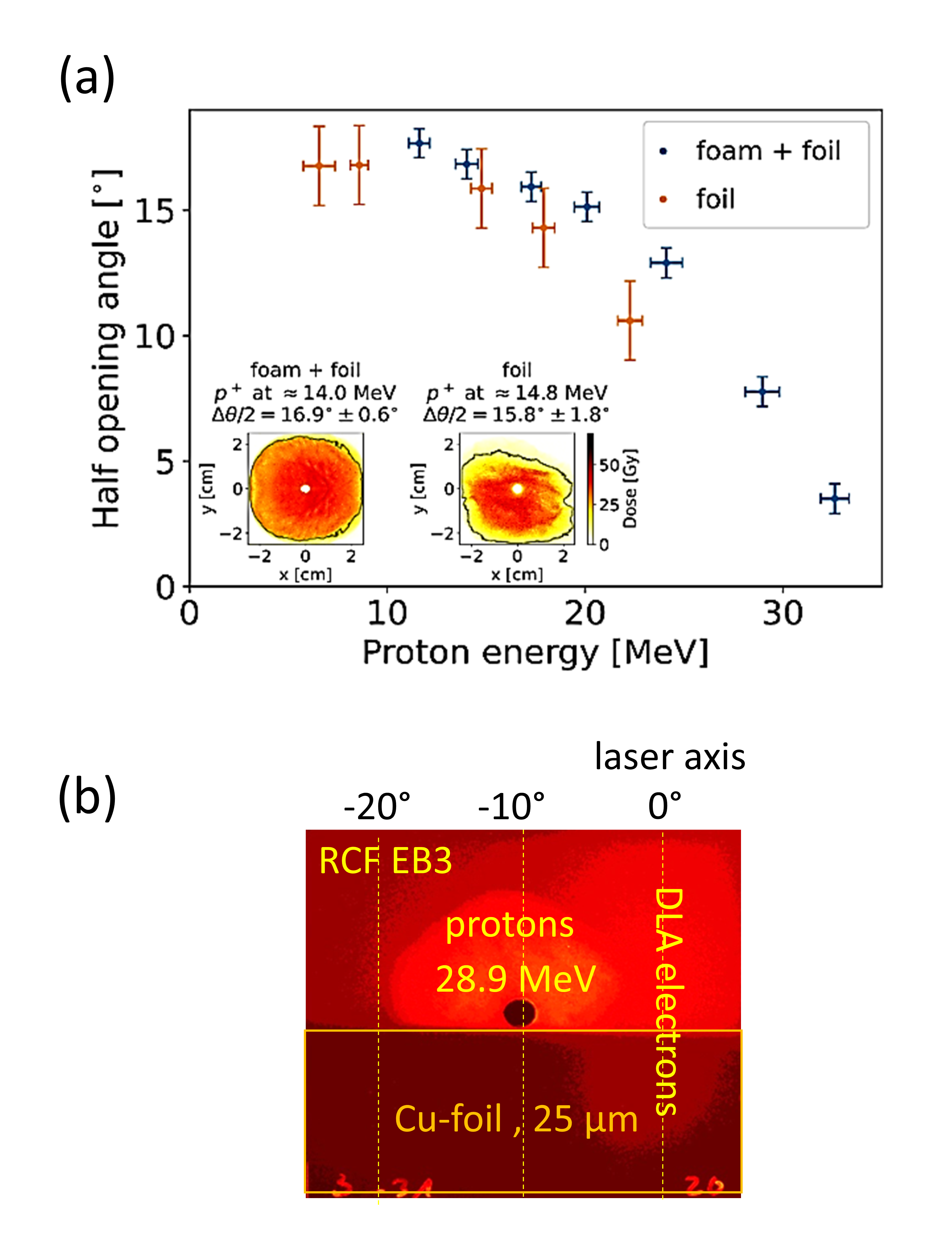}
\caption{\label{fig:4}
Proton beam opening angle in dependence on energy for two different target set-ups. The insets show the angular distribution of the reconstructed RCF dose for laser interaction with a ``foam-foil'' target and a bare foil at a proton energy of \(14\,\mathrm{MeV}\) (a); RCF image of the proton beam positioned around target normal (\(-10^\circ\) to laser axis) and the DLA beam directed along the laser axis (\(0^\circ\)) (b).
}
\end{figure}

In contrast to the foam-foil target, the proton signal from the bare foil appears irregular and has a slightly narrower opening angle that rapidly decreases  from a \(17^\circ\) to \(10^\circ\) half angle (FWHM) across the \(7\text{--}20\,\mathrm{MeV}\) energy range. However, for the foam-foil target, the opening angle remains relatively constant between \(18^\circ\) and \(15^\circ\) up to \(20\,\mathrm{MeV}\), as illustrated in Fig.~\ref{fig:4}(a). In both experimental configurations, the size of the lateral beam was defined to encompass \(95\%\) of the total RCF dose; for the bare foil, the irregular profile was approximated by a circle of equivalent area to facilitate a direct comparison.

Figure~\ref{fig:4}(b) shows the position of the \(28.9\,\mathrm{MeV}\) proton beam on the RCF, centered relative to the target normal (\(-10^\circ\) to the laser axis) and the position of DLA electrons directed along the laser axis (\(0^\circ\)). The RCF image belongs to the second row of Figure~\ref{fig:3}.

The absolute proton counts were obtained from the signals of the RCF stack. The dose in each film layer was converted into deposited energy using the HD-V2 and EBT-3 film calibration. The proton spectrum was then reconstructed following the standard spectral unfolding procedure described in detail in~\cite{schollmeier2014improved}. Proton numbers were integrated over the beam area containing 95\% of the dose. Analysis of the proton energy and angular distributions reveals a clear performance trend: for proton energies exceeding \(7\,\mathrm{MeV}\), the foam-foil target yielded a 1.7-fold increase in particle number and a twofold increase in laser-to-proton energy conversion efficiency compared to the bare-foil. These enhancement factors scaled even more significantly at higher energies (\(>15\,\mathrm{MeV}\)), rising to 5.6 and 6.4, respectively.

In absolute terms, the number of protons for the energies \(>7\,\mathrm{MeV}\) increased from \(2 \times 10^{11}\) protons in the case of bare foil vs. \ \(3.3 \times 10^{11}\) in the case of foam-foil, with the total kinetic energy carried by these protons rising from \(0.34\,\mathrm{J}\) to \(0.72\,\mathrm{J}\). This represents a twofold improvement in the conversion efficiency from \(0.7\%\) to \(1.4\%\) of the \(50\,\mathrm{J}\) on-target laser energy. In the \(>15\,\mathrm{MeV}\) energy range, the disparity was even more pronounced: the foam-foil configuration produced \(10^{11}\) protons/shot with a conversion efficiency of \(0.64\%\), whereas in the case of bare foil only \(1.8 \times 10^{10}\) protons with \(0.1\%\) efficiency have been measured.

To characterize proton-induced nuclear activation reactions~\cite{Yang.2004} in the CHO-foam experiments, a secondary target stack consisting of V, Cu, Ti, and Au foils (each \(25\,\mu\mathrm{m}\) thick) was positioned upstream of the RCF stack, as depicted in Fig.~\ref{fig:1}. Following each laser shot, the gamma-ray spectra of the activated samples were measured using a high-purity germanium (HPGe) detector. To ensure statistical consistency, a measurement duration of \(2.03\) hours was maintained for both the bare-foil and foam-foil configurations. Prominent gamma-emission lines corresponding to the following (p,xn) reactions were identified: \(^{51}\mathrm{V}(p,n)^{51}\mathrm{Cr}\), \(^{63}\mathrm{Cu}(p,n)^{63}\mathrm{Zn}\), \(^{63}\mathrm{Cu}(p,2n)^{62}\mathrm{Zn}\), \(^{48}\mathrm{Ti}(p,n)^{48}\mathrm{V}\), \(^{197}\mathrm{Au}(p,n)^{197m}\mathrm{Hg}\) and \(^{197}\mathrm{Au}(p,3n)^{195m}\mathrm{Hg}\).

By comparing the isotope yields between the target setups with bare foil and foam-foil, we observed significantly higher yields for the latter configuration, particularly for reactions characterized by high proton threshold energies. For example, the yield of the reaction \(^{63}\mathrm{Cu}(p,2n)^{62}\mathrm{Zn}\) with a threshold energy of \(13.47\,\mathrm{MeV}\) increased 15-fold from \((1.19 \pm 0.97) \times 10^{5}\) in the case of the foil to \((1.75 \pm 0.12) \times 10^{6}\) with foam-foil. Similarly, the yield of \(^{197}\mathrm{Au}(p,3n)^{195m}\mathrm{Hg}\) (\(17.32\,\mathrm{MeV}\)) increased tenfold from \((6.04 \pm 1.31) \times 10^{5}\) to \((5.79 \pm 0.60) \times 10^{6}\) when foam-foil is used.

Table~\ref{tab:shot_statistics} summarizes the number of PHELIX shots for
which the proton cutoff energy fell within the indicated energy ranges for
foam--foil targets at different delays between the ns and sub-ps pulses. At
the optimum delay (\(3\,\mathrm{ns}\) for CHO and \(1.5\,\mathrm{ns}\) for
CNF), proton cutoff energies of \(30\text{--}35\,\mathrm{MeV}\) were obtained
in 13 out of 16 shots. This corresponds to an increase in the
proton cutoff energy by up to a factor of \(1.5\) compared to bare-foil
targets, with shot-to-shot reproducibility of up to \(75\%\) in case of CHO and \(85\%\) for CNF.

Two-dimensional hydrodynamic simulations of foam irradiation by a ns pulse, which account for foam structure~\cite{Rosmej.2025,Gyrdymov.2026}, show that the plasma profile in both cases is presented by a low density up-ramp and approximately \(100\,\mu\mathrm{m}\) long NCD region (see more details in the 3D PIC simulations).

In contrast to the coarser sub-microstructure of CHO foam, the use of nanostructured CNF foam under high laser contrast conditions also leads to generation of the DLA electrons and an increase in the proton cutoff energy. However, the use of less intense and shorter ns-pulse compared to that applied to CHO foam yields very stable results with a higher cutoff energy of up to \(33\text{--}35\,\mathrm{MeV}\) (see Table~\ref{tab:shot_statistics}).

\begin{table*}
\caption{\label{tab:shot_statistics}
Number of PHELIX shots for which the measured proton cutoff energy fell within
the indicated energy interval. Results are grouped according to foam type and
the delay between the ns and sub-picosecond ps laser pulses. The ns pulse contained \(0.3\%\) of the energy of the main ps laser pulse.}
\begin{ruledtabular}
\begin{tabular}{lccccc}
\textbf{Proton cutoff energy}
& \multicolumn{4}{c}{\textbf{CNF foam--foil}}
& \textbf{CHO foam--foil} \\

\textbf{}
& \multicolumn{4}{c}{\( 1.5\text{--}3\,\mathrm{mg/cm^3}\),
\(400\,\mu\mathrm{m}\)}
& \(2\,\mathrm{mg/cm^3}\), \(450\text{--}500\,\mu\mathrm{m}\) \\

\textbf{ns-pulse duration and shape}
& \multicolumn{4}{c}{\(1.5\,\mathrm{ns}\) (FWHM), triangular}
& \(3\,\mathrm{ns}\) (FWHM), rectangular  \\ \hline

\(30\text{--}35\,\mathrm{MeV}\)
& -- & -- & 7 & -- & 6 \\

\(25\text{--}27\,\mathrm{MeV}\)
& \(2^{*}\) & 2 & 1 & 1 & 2 \\

\(13\text{--}16\,\mathrm{MeV}\)
& -- & -- & -- & -- & \(2^{*}\) \\ \hline

\textbf{Delay between ns and ps pulses}
& \(0\,\mathrm{ns}\)
& \(1\,\mathrm{ns}\)
& \(1.5\,\mathrm{ns}\)
& \(2\,\mathrm{ns}\)
& \(3\,\mathrm{ns}\)
\end{tabular}
\end{ruledtabular}

\vspace{1mm}
\raggedright
\(^*\) High-contrast shot.
\end{table*}

The \(10\,\mu\mathrm{m}\) thickness of the backing foil has not yet been optimized and remains a subject of future investigation. Nevertheless, employing relatively thick foils as a foam substrate is a critical prerequisite for generating a proton beam centered precisely along the target normal, particularly when mitigating the effects of target preheating by ASE or by a ns-pulse used in this work. The thermal loading can lead to surface deformations and the subsequent deflection of the proton beam direction from the target normal or, in case of the rear-side expansion, to lowering of cut-off energy.

Beyond enhancing TNSA-driven proton acceleration, low-density foams can effectively homogenize spatial irregularities in the laser energy distribution on-target. Such smoothing may be of interest for applications sensitive to beam uniformity, such as proton radiography and direct-drive ICF~\cite{Tabak.1990,Guskov.2026}.

\begin{figure*}
\centering
\includegraphics[width=\textwidth]{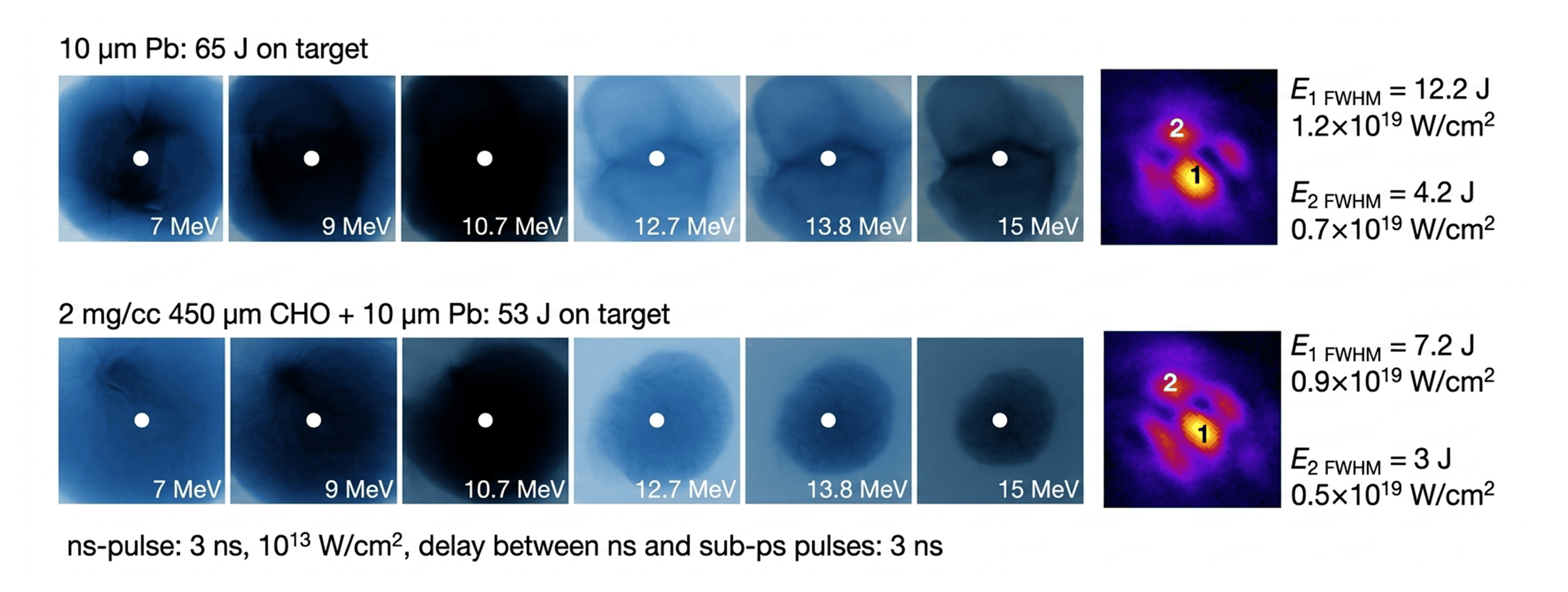}
\caption{\label{fig:5}
RCF images of proton angular distribution obtained in PHELIX shots on \(10\,\mu\mathrm{m}\) lead foil (first image row) and on foam-lead foil (second image row) using a laser pulse with irregular energy distribution within a focal spot, shown on the right side. The high-intensity ``hot spots'' within the focal region are denoted as regions 1 and 2, each characterized by its respective fraction of enclosed laser energy at FWHM and peak intensity.
}
\end{figure*}

The laser-energy smoothing was demonstrated in PHELIX experiments using a highly irregular focal spot, characterized by a non-Gaussian distribution with multiple hot spots reaching \(\sim 10^{19}\,\mathrm{W/cm^2}\) intensity (see the laser intensity distribution in the right panel of Fig.~\ref{fig:5}). In shots utilizing a bare \(10\,\mu\mathrm{m}\)-thick lead foil under high-contrast conditions, these focal irregularities are directly imprinted onto the resulting TNSA proton distribution, as recorded by the RCF stack (Fig.~\ref{fig:5}, first row). In contrast, when the lead foil is coated with a \(2\,\mathrm{mg/cm^3}\) CHO foam layer and pre-ionized by a nanosecond pulse, the proton beam profile becomes significantly more uniform (Fig.~\ref{fig:5}, second row) throughout the entire RCF-stack. The laser energy distribution of the ns-pulse inside the focal spot was similar to that of the sub-ps pulse, as both were focused onto the target by the same focusing parabola. During the \(10^{13}\,\mathrm{W/cm^2}\) ns-pulse, thermal and homogenization waves in the foam also propagate in the radial direction at a velocity of \(\sim 6 \times 10^{6}\,\mathrm{cm/s}\) in~\cite{Rosmej.2025}, extending across \(300\text{--}400\,\mu\mathrm{m}\) within \(3\,\mathrm{ns}\). This suggests that the relativistic sub-ps pulse enters the radially homogeneous plasma profile. Later, both ballistic and magnetic merging of separate e-beam currents originated from the laser hot spots is possible. Each hot spot carries a power far above the critical power for relativistic self-focusing and forms its own channel. With the measured half-opening angle of $12^\circ$ of the DLA beam (Fig.~2(a)), electron beams from hot spots $15$--$20\,\mu\mathrm{m}$ apart overlaps after $\approx 40$--$50\,\mu\mathrm{m}$ of propagation, much less than the $\approx 100\,\mu\mathrm{m}$ NCD layer and the up-ramp. In addition, the parallel electron currents propagating in the NCD plasma, can attract each other magnetically and merge into a single channel, as described in~\cite{Pukhov.2003}. From the present data we cannot separate channel merging from ballistic overlap. A detailed investigation of the mechanisms underlying the smoothing of the laser energy profile is beyond the scope of this work.

\subsection{3D PIC simulation of the DLA-based proton acceleration}

The full 3D Particle-In-Cell (PIC) simulations of the DLA process in pre-ionized foams were performed using the Virtual Laser Plasma Laboratory (VLPL) code~\cite{Pukhov.1999b} for the PHELIX laser parameters used in the experiment: the FWHM duration of the Gaussian laser pulse was \(0.7\,\mathrm{ps}\), the elliptical focal spot had FWHM diameters \(16.2\,\mu\mathrm{m}\) and \(14.7\,\mu\mathrm{m}\), the laser energy within FWHM reached \(E_{\mathrm{FWHM}}=17.4\,\mathrm{J}\).

This results in a laser intensity of \(1.7\times10^{19}\,\mathrm{W/cm^2}\) with a corresponding normalized laser field amplitude \(a_0=3.55\), where \(a_0=eE_{y0}/(m_ec\omega)\), \(E_{y0}\) is the electric field amplitude of the laser pulse, \(\omega\) is its frequency, \(m_e\) and \(e\) are the mass of electron at rest and its charge, respectively (with scaling \(a_0^2=0.73\times I_{\mathrm{L},18}\lambda^2\), where the laser intensity \(I_{\mathrm{L},18}\) is normalized to \(10^{18}\,\mathrm{W/cm^2}\) and the laser wavelength is \(\lambda = 1\,\mu\mathrm{m}\).

The plasma was represented by electrons and fully ionized ions of carbon, hydrogen, and oxygen, in correspondence with the chemical composition of the polymer foam; see, e.g.,~\cite{Borisenko.2007,Khalenkov.2006}. The ion motion across the channel was taken into account. The simulation box had dimensions \(500 \times 80 \times 80\,\mu\mathrm{m}^3\) (\(450\,\mu\mathrm{m}\) was occupied by plasma and \(50\,\mu\mathrm{m}\)-by vacuum) and absorbing boundary conditions for both particles and fields in all directions. To resolve the interaction, the numerical grid utilized a cell size \(0.1\,\mu\mathrm{m}\) along the \(x\)-direction (the axis of laser propagation) and \(0.5\,\mu\mathrm{m}\) in the transverse \(y\)- and \(z\)-directions, with the \(y\)-axis corresponding to the laser polarization. Each cell contained 4 electrons and one ion of each species. The 2D HD simulations modeled the interaction of a \(1.2 \times 10^{13}\,\mathrm{W/cm^2}\), \(3\,\mathrm{ns}\) long pulse with a structured \(\mathrm{C}_{12}\mathrm{H}_{16}\mathrm{O}_{8}\) foam of \(2\,\mathrm{mg/cm^3}\) density and \(450\,\mu\mathrm{m}\) thickness, described in detail in~\cite{Rosmej.2025}. The motion of the ions across the channel was taken into account. The resulting electron density profile along the laser propagation axis, evaluated at the arrival time of the relativistic short pulse, was implemented as the initial plasma profile for the 3D PIC simulations.

At the moment of the relativistic pulse arrival, the plasma profile consists of a region with subcritical electron density, directly heated by a nanosecond pulse, a shock region, and a plateau with an electron density close to the critical value; this plateau ends at a sharp right boundary corresponding to the interface between the foam and the foil (the foil itself was not considered at this stage of the simulation due to high computational costs).

In the case of a \(3\,\mathrm{ns}\) delay between the ns- and sub-ps pulses, the thickness of the NCD region decreases from an initial \(450\,\mu\mathrm{m}\) to \(100\,\mu\mathrm{m}\), due to the propagation of a shock wave within the foam and the expansion of the plasma toward the laser, driven by a rarefaction wave~\cite{Rosmej.2025}. The near-critical density plasma region corresponds to the foam domain, which has an initial mass density of \(2\,\mathrm{mg/cm^3}\) and a corresponding electron density of \(0.65n_c\) with \(n_c=10^{21}\,\mathrm{cm^{-3}}\) in the case of complete ionization of all atoms.

The assumption of complete ionization is supported by the role of the PHELIX picosecond pre-pulse, whose intensity increases from \(10^{13}\) to \(10^{17}\,\mathrm{W/cm^2}\) over \(\sim~70\text{--}100\,\mathrm{ps}\); this pre-pulse possesses sufficient intensity and duration to heat, collisionally ionize, and homogenize the NCD region, which was not fully ionized and homogenized during exposure to the ns-pulse~\cite{Rosmej.2025}.

\begin{figure*}
\centering
\includegraphics[width=\textwidth]{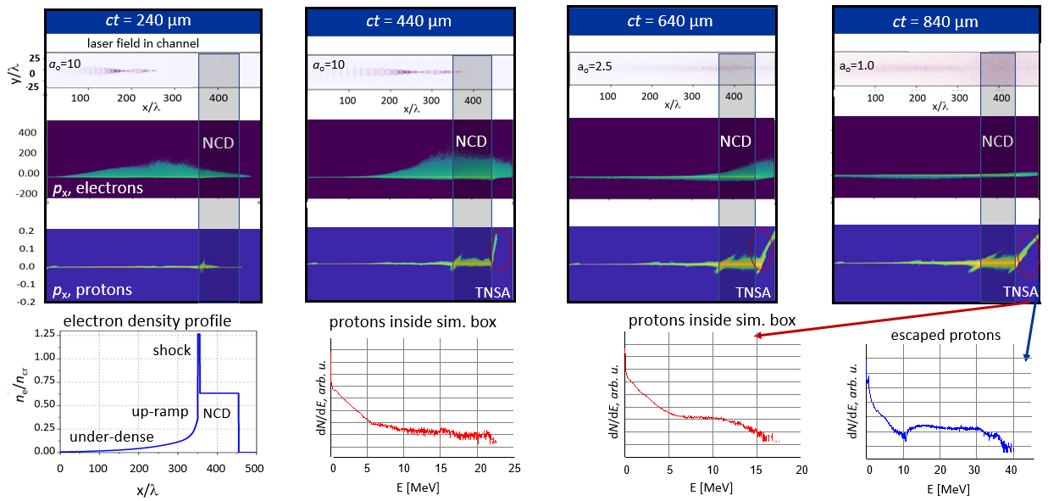}
\caption{\label{fig:6}
Snapshots of the normalized laser field \(a\) (first row), with the laser amplitude \(a_0\) changing from 10 to 1 at later times; normalized electron and proton momentum \(p_x/mc\) in the phase space (\(p_x,x\)) vs.\ \(x\) (laser propagation direction) where \(m\) is electron or proton mass, respectively (second and third rows); proton spectra inside the simulation box (red curve) and protons that escape the simulation box (blue curve) (last row). The simulation results are presented at different interaction moments \(ct\), where \(c\) is the speed of light and \(t\) is the time, calculated from the moment of the laser pulse maximum at the left boundary of the simulation box. Left side of the bottom row displays the initial electron density plasma profile derived from 2D HD simulations~\cite{Rosmej.2025}, which served as the input profile for the 3D PIC simulations.
}
\end{figure*}

Figure~\ref{fig:6} presents the results of full 3D PIC simulations, characterizing electron and proton acceleration during the interaction of the PHELIX sub-ps pulse with the pre-expanded plasma. The simulation specifically models the case of a \(3\,\mathrm{ns}\) temporal delay between the ns heating pulse and the relativistic sub-ps pulse, reflecting the experimental conditions optimized for foam homogenization and enhanced proton acceleration. The plasma density profile was adopted from Fig.~4(d) of Ref.~\cite{Rosmej.2025}.

The first row displays snapshots of the oscillating laser field \(a\) during propagation of the laser pulse in plasma, while the second and third rows show the normalized electron and proton momenta (\(p_x/m_ec\) and \(p_x/m_ic\)) as a function of the laser propagation axis \(x\) for various moments \(ct\).

The left part of the bottom row illustrates the initial electron density plasma profile adopted from 2D HD simulations~\cite{Rosmej.2025}, which served as the input for the 3D PIC simulations. Also shown here are the energy spectra of protons at \(ct=440\,\mu\mathrm{m}\) and \(840\,\mu\mathrm{m}\) (where \(c\) is the speed of light and \(t\) is the time elapsed since the moment the peak of the laser pulse enters the left boundary). The spectra distinguish between protons located inside the simulation box (red curve) and those that have crossed it (blue curve).

Between \(ct=240\text{--}440\,\mu\mathrm{m}\), the normalized laser field amplitude increases from its vacuum value \(a_0=3.5\) to a peak of \(a_0=10\) within the relativistic plasma channel. This significant increase is driven by relativistic self-focusing, occurring primarily at the steep density up-ramp and within the near-critical density (NCD) region as discussed in~\cite{Rosmej.2025}. This field enhancement allows the pulse to penetrate the high-density shock region. Within the NCD plasma, electrons gain energy through direct laser acceleration, where betatron oscillations in the self-generated relativistic ion channel become resonant with the Doppler-shifted laser frequency~\cite{Pukhov.1999,Pukhov.2003}. By \(ct=440\,\mu\mathrm{m}\), the Lorentz factor \(\gamma\) of the DLA-electrons reaches 200. At subsequent times, as the electron bunch exits the NCD region, the laser field amplitude drops below its initial value to \(a_0=1\text{--}2.5\).

During the initial phase (\(ct=240\,\mu\mathrm{m}\)), protons acquire only negligible momentum as the laser-accelerated electrons pass through the shockwave region and enter the NCD plateau. A sharp increase in proton momentum is observed at \(ct\geq440\,\mu\mathrm{m}\) as the DLA electrons reach the sharp rear boundary of the NCD plasma and escape the target. In the experiment, this sharp interface was provided by the \(10\,\mu\mathrm{m}\) Au-foil. Notably, at \(ct\geq640\,\mu\mathrm{m}\), even as the laser amplitude \(a_0\) drops below its initial vacuum value, the electrons remain effectively confined within the ion channel by self-generated quasistatic electric and magnetic fields (see the electron density distribution within relativistic ion channel in Fig.~\ref{fig:8}(b)). This confinement ensures that super-ponderomotive electrons enter the rear boundary while maintaining high density, thereby maximizing the resulting field of the sheath layer and the proton cutoff energy.

\begin{figure*}
\centering
\includegraphics[width=\textwidth]{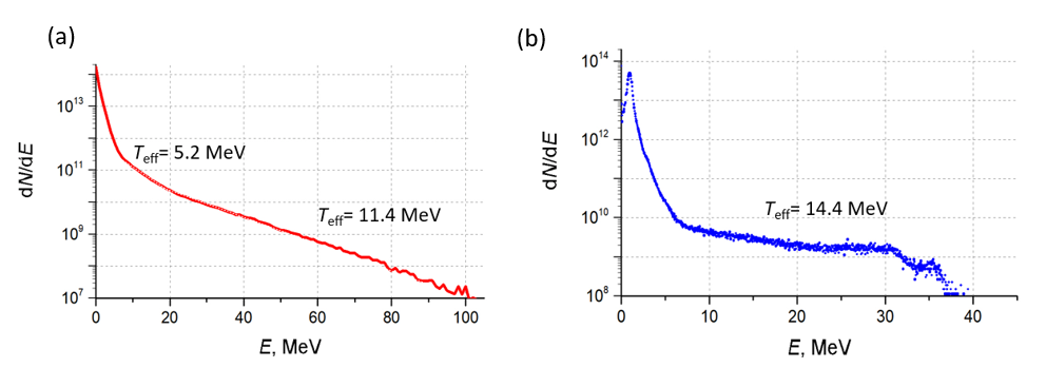}
\caption{\label{fig:7}
The cumulative energy distributions of the electrons (a) and protons (b) that have left the simulation box were integrated up to \(ct=2400\,\mu\mathrm{m}\) (\(7.7\,\mathrm{ps}\)), the point at which acceleration is complete. Green dots in the proton spectrum represent experimental data points from Fig.~\ref{fig:2}(b), multiplied by the energy-dependent beam opening angle in steradians (Fig.~\ref{fig:4}(a)).
}
\end{figure*}

Figure~\ref{fig:7} presents the cumulative energy distributions of the electrons and protons that have exited the simulation domain, integrated up to \(ct=2400\,\mu\mathrm{m}\) (\(7.7\,\mathrm{ps}\)), which capture the full history of the acceleration process and provide a direct comparison to the experimentally measured spectra.

The three-dimensional PIC simulations yield an electron energy distribution that can be characterized by a three-temperature Maxwellian-like function. This distribution features a ``low'' effective temperature of \(1\,\mathrm{MeV}\) corresponding to the ponderomotive component of the spectrum, and a significantly higher effective temperature of \(5.2\,\mathrm{MeV}\) in the electron energy range \(8\text{--}20\,\mathrm{MeV}\) and \(11.4\,\mathrm{MeV}\) (\(>20\,\mathrm{MeV}\)) defining the super-ponderomotive, high-energy tails.

Electron energies reach up to \(90\,\mathrm{MeV}\) at a level of \(dN_e/dE=5\times10^{7}\,\mathrm{MeV^{-1}}\), which corresponds to the experimental detection threshold. It is worth noting that this simulated electron temperature is slightly lower than the local value measured along the laser axis (Fig.~\ref{fig:2}(a)), since the simulated spectrum is integrated for all electrons having a positive forward momentum (\(p_x>0\)).

The proton spectrum also exhibits two clearly distinguishable regions: a low-energy region, which was not measured in the experiment and can be described by an exponent with an effective temperature of approximately \(1\,\mathrm{MeV}\), and a high-energy region (\(>7\,\mathrm{MeV}\)) with a plateau-like distribution with an effective temperature of \(14.4\,\mathrm{MeV}\) and a sharp cut-off energy at \(35\text{--}37\,\mathrm{MeV}\).

Overall, the simulated spectra show good qualitative agreement with the experimental data presented in Fig.~\ref{fig:2}. At the same time, the number of protons in the \(10\text{--}20\,\mathrm{MeV}\) energy range is underestimated by a factor of 6 compared to the experiment, whereas at higher energies, where DLA electrons make a major contribution to TNSA, the agreement is good. This discrepancy can be reduced by accounting for a foil on the rear side of the foam. Since the proton spectra in Figures~\ref{fig:2}(b) and~\ref{fig:9}(b) are plotted in different units, the beam opening angle as a function of energy (Fig.~\ref{fig:4}(a)) was used for the comparison between simulations and the experiment (Fig.~\ref{fig:2}(b)).

\subsection{3D PIC modeling of the interaction of DLA electrons with a foil}

To gain further insights into proton acceleration using foam-foil targets, we conducted 3D PIC simulations with the same VLPL code. The temporal and spatial profiles of the laser pulse---with a pulse duration of \(0.7\,\mathrm{ps}\) (FWHM) and an elliptical focal spot of \(15\,\mu\mathrm{m}\times12\,\mu\mathrm{m}\) (FWHM)---were approximated by Gaussian distributions. The resulting peak intensity was \(2.5\times10^{19}\,\mathrm{W/cm^2}\), corresponding to \(a_0=4.28\).

The target was represented by a \(100\,\mu\mathrm{m}\) thick NCD layer followed by a solid foil. A homogeneous NCD plasma was composed of electrons, fully ionized ions of carbon, hydrogen and oxygen, where the electron density is \(n_{e,\mathrm{NCD}}=0.65n_c\) and the ion fraction is in accordance with the chemical composition of the foam \(\mathrm{C}_{12}\mathrm{H}_{16}\mathrm{O}_{8}\).

An overdense plasma foil with electron density \(n_{e,\mathrm{foil}}=15n_c\) and thickness of \(10\lambda\) was used to represent the gold foil used in the experiment. A thin CH layer was attached at the rear of the foil with \(n_{e,\mathrm{CH}}=15n_c\), \(n_{\mathrm{C}^{6+}}:n_{\mathrm{H}^{+}}=1:1\) and thickness of \(0.2\lambda\). We used 4 numerical particles per cell for electrons and protons in the CH layer, 1 for the other ions of each type. The simulation box had dimensions of \(250\times150\times150\,\mu\mathrm{m}^3\). The first \(10\lambda\) and the last \(140\lambda\) space in \(x\)-dimension are vacuum initially. The longitudinal resolution is \(h_x=0.025\lambda\) and in transverse, for the box within \(\lvert y,z\rvert<15\lambda\), a finer resolution of \(h_y=h_z=0.5\lambda\) is used, while outside this region, the cell size increases exponentially with a factor of 1.05 to save computational resources. For the comparison case with a foil only, a preplasma with scale length of \(4\lambda\) is put in front of the foil.

\begin{figure*}
\centering
\includegraphics[width=\textwidth]{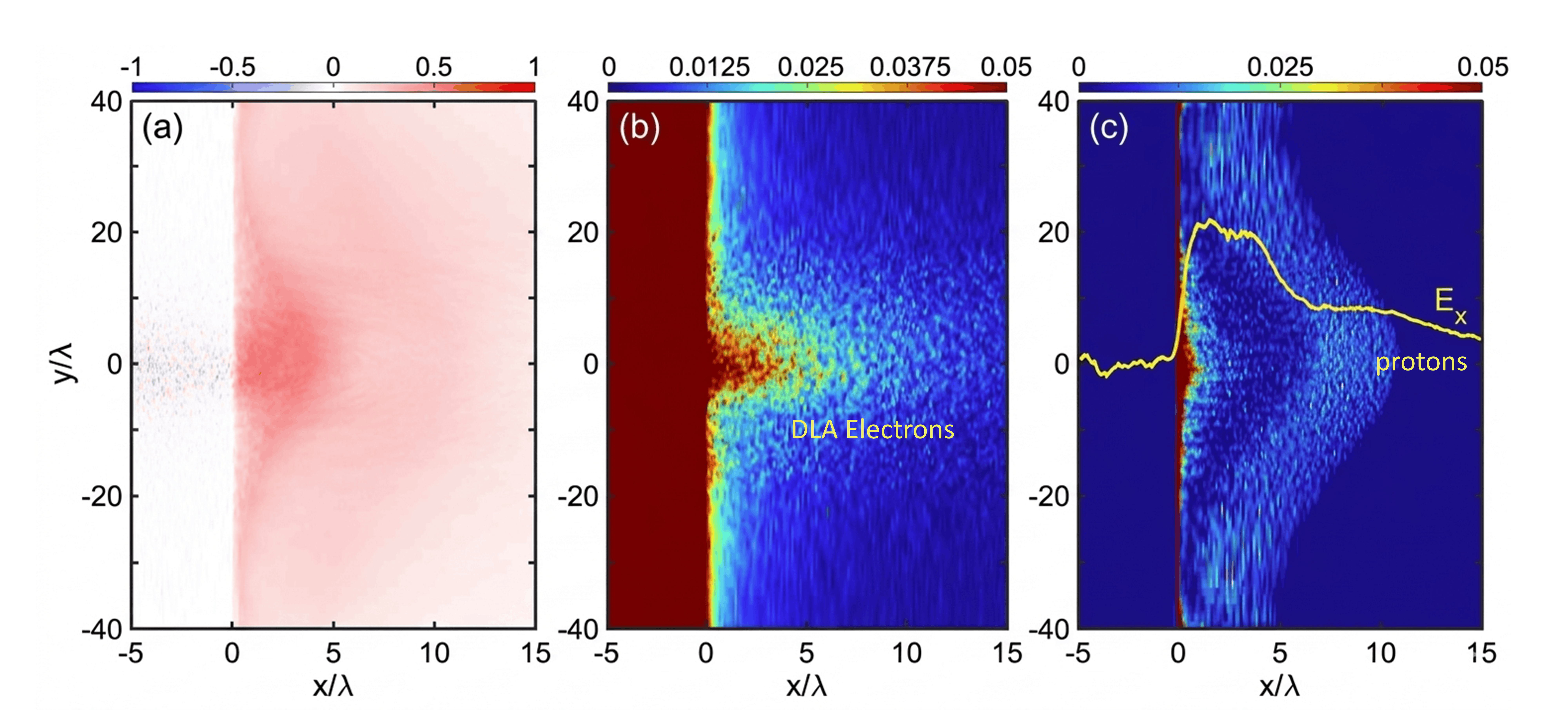}
\caption{\label{fig:8}
3D PIC simulation results of the foam-foil case at the moment when DLA electrons generated in the NCD part pass through the rear of the foil. Here are shown the longitudinal TNSA field \(E_x/E_0\), where \(E_0=mc\omega_0/e\approx3.05\cdot10^{6}\,\mathrm{V/\mu m}\) (a), the electron density \(n_e/n_c\) (b) and proton density \(n_p/n_c\) (c). In (c), the yellow line depicts the 1D cut of the \(E_x\)-field, which is amplified by a factor of 40 to show it clearly, demonstrating that around accelerating proton level, the \(E_x\)-field has a plateau.
}
\end{figure*}

Figure~\ref{fig:8} presents the simulation results for the \(100\,\mu\mathrm{m}\) NCD plasma--foil configuration during the time when the DLA-accelerated electrons traverse the foil and emerge at its rear surface. Shown are the longitudinal electric field \(E_x/E_0\) (a) where \(E_0=mc\omega_0/e\approx3.05\cdot10^6\,\mathrm{V/\mu m}\), the electron density \(n_e/n_c\) (b) and the proton density \(n_p/n_c\) (c), normalized to the critical density. In panel (c), the yellow curve represents a one-dimensional cut of the longitudinal accelerating electric field with a profile defined by strong field gradients around the carbon layer and by the plateau-like extended sheath at the position of the proton layer. A key feature of this regime is that, in the vicinity of the accelerating proton layer, the local electron density \(n_e\approx0.03n_c\) exceeds the proton density \(n_p\leq0.02n_c\) and that the Debye length \(r_D=\sqrt{T_e/4\pi n_e^2}\) in case of DLA electrons reaches value of several micrometers and becomes comparable to or exceeds the proton layer thickness. Notably, on the plateau, the strength of the sheath field has a value of \((1\text{--}2)\times10^{12}\,\mathrm{V/m}\) (Fig.~\ref{fig:8}(c)).

\begin{figure*}
\centering
\includegraphics[width=\textwidth]{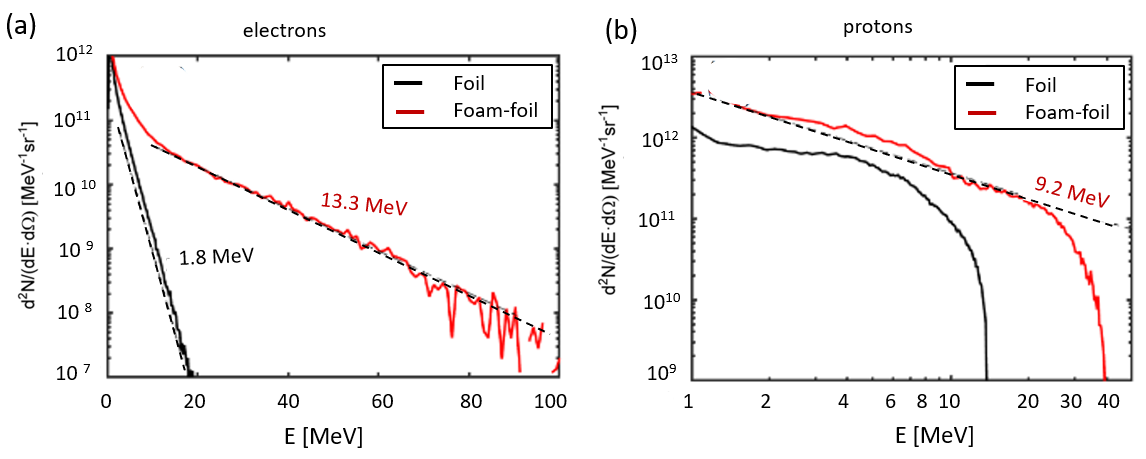}
\caption{\label{fig:9}
3D PIC simulation results for the electron (a) and proton (b) energy distributions along the target normal for the foil (black curves) and foam--foil (red curves) targets. The experimentally measured proton fluence
as a function of energy is shown by blue dots for the foil target and by green dots for the foam--foil target.
}
\end{figure*}

Consequently, a plateau-like structure of the accelerating electric field is formed, as highlighted by the yellow curve in Fig.~\ref{fig:8}(c). In this regime, the entire leading proton population is accelerated within a sheath whose scale is comparable to the Debye length. This results in a more uniform acceleration across the proton bunch and leads to the formation of a relatively flat energy spectrum, retrievable also in the high energy tail of the experimentally recorded spectra. Figures~\ref{fig:9}(a), (b) demonstrate simulated electron and proton spectra in the case of foil and foam-foil targets.

The electron energy distribution (Fig.~\ref{fig:9}(a)) shows a good agreement with the experiment in terms of the beam charge and effective temperature for both the foil and the foam-foil targets (Fig.~\ref{fig:2}(a)).  In Fig.~\ref{fig:9}(b), similar to the experimental findings, a distinct difference is observed in the proton energy distributions with a higher cutoff energy for the foam-foil target. This highlights the role of DLA electrons in modifying the typical structure of the sheath field at the rear of the target.

In the foil case, the simulated proton fluence agrees well with the experimental points, while in the case of the foam+foil target it is twice the measurement. This can be explained by the plasma geometry used in the simulations, in which the long-scale underdense part of the plasma was neglected. In this case, the laser underwent strong self-focusing while propagating through the \SI{100}{\micro\metre}-thick NCD plasma and reached the foil with an intensity of approximately \(10^{20}\,\mathrm{W/cm^2}\) (\(a_0\approx10\)). This contrasts with the simulations shown in Fig.~\ref{fig:7}, which account for the realistic plasma density profile.

\subsection{Optimized thickness of the NCD foam layer for enhanced TNSA}
Our experiments demonstrated that not every foam thickness can lead to enhanced proton cut-off energy, even when the energy distributions of the DLA electrons remain highly similar. Given a set of predefined laser parameters and a fixed initial foam target topology, the pre-plasma profile can be tailored to optimize TNSA performance by carefully controlling the laser pre-pulse or adjusting the initial foam thickness.

\begin{figure*}
\centering
\includegraphics[width=\textwidth]{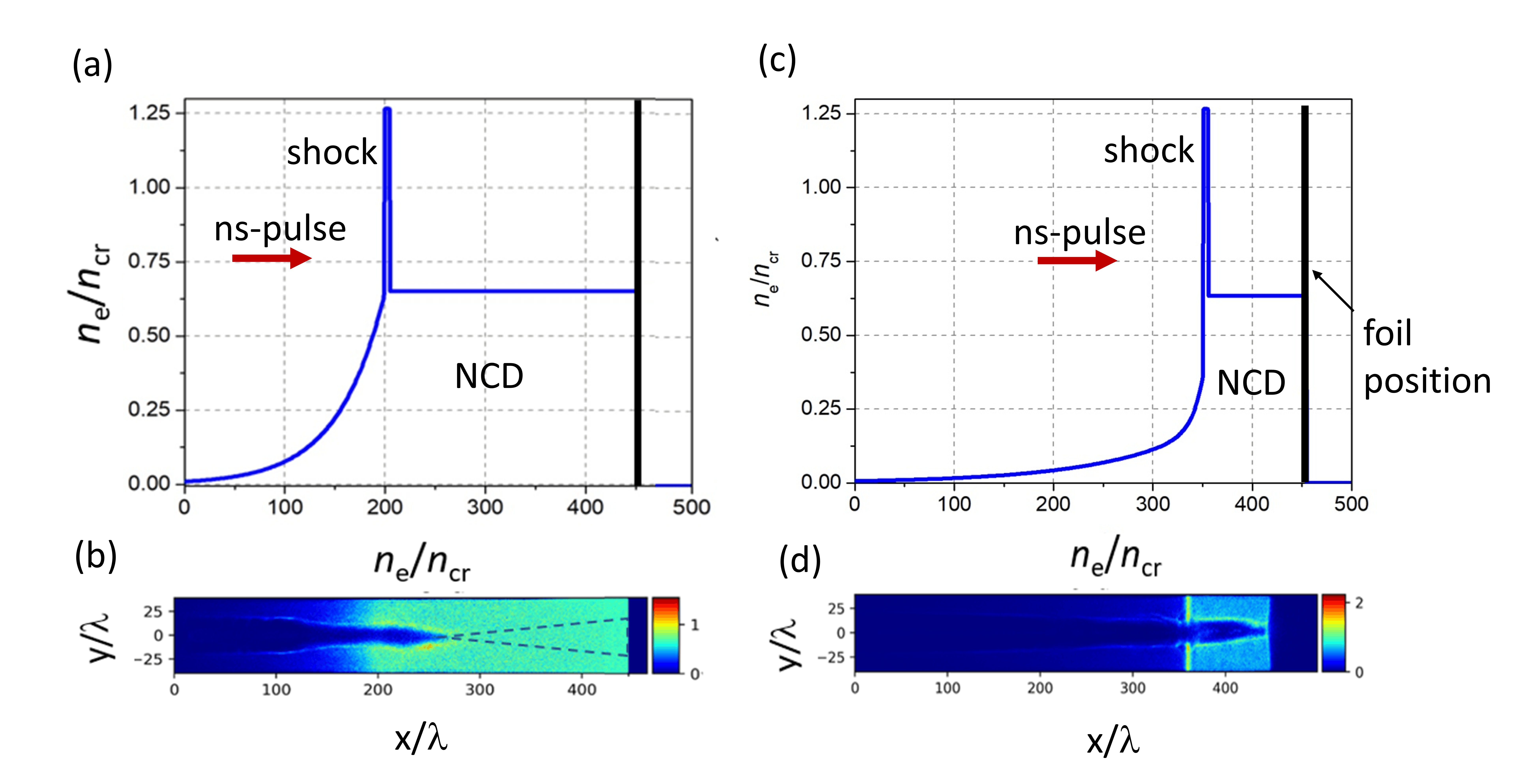}
\caption{\label{fig:10}
Electron density profiles after irradiation of structured foam layer of \(2\,\mathrm{mg/cm^3}\) volume density and \(450\,\mu\mathrm{m}\) thickness with \(1.2\times10^{13}\,\mathrm{W/cm^2}\) pulse of \(3\,\mathrm{ns}\) duration at \(1\,\mathrm{ns}\) (a) and at \(3\,\mathrm{ns}\) (c) as a result of 2D hydrodynamic simulations. The time is calculated from the rising edge of the ns-pulse, the density profiles adopted from Ref.~\cite{Rosmej.2025} were used for 3D PIC simulations. The lower panels (b, d) present relativistic plasma channel resulted from 3D PIC simulations of the interaction of the PHELIX pulse with the corresponding plasma profiles shown in (a) and (c).
}
\end{figure*}

Figures~\ref{fig:10}(a) and~\ref{fig:10}(c) display the electron density profiles resulting from the irradiation of the structured foam layer by a nanosecond pulse with an intensity of \(1.2 \times 10^{13}\,\mathrm{W/cm^2}\) and a total duration of \(3\,\mathrm{ns}\). The profiles correspond to snapshots captured at \(1\,\mathrm{ns}\) (a) and \(3\,\mathrm{ns}\) (c) relative to the rising edge of the ns laser pulse. As previously noted, these density profiles were extracted from two-dimensional hydrodynamic modeling of the nanosecond laser pulse interaction with the porous CHO foam~\cite{Rosmej.2025} and adopted for the 3D PIC simulations.

Figures~\ref{fig:10}(b) and~\ref{fig:10}(d) present the electron density distribution inside the relativistic ion plasma channels near the onset of laser energy depletion (\(ct=840\,\mu\mathrm{m}\)), illustrated as a function of the initial NCD layer thickness. These profiles are obtained via 3D PIC simulations modeling the interaction of the PHELIX laser pulse with the corresponding plasma density profiles shown in Figs.~\ref{fig:10}(a) and~\ref{fig:10}(c). In the \(1\,\mathrm{ns}\) case, where the NCD region remains \(300\,\mu\mathrm{m}\) thick, the sub-ps PHELIX pulse depletes at a distance of \(250\text{--}300\,\mu\mathrm{m}\) from the foil (Fig.~\ref{fig:10}(b)). In contrast, the \(3\,\mathrm{ns}\) plasma profile, characterized by a more extended density up-ramp and a reduced NCD thickness of \(100\,\mu\mathrm{m}\), allows the laser pulse to propagate to the foil surface (Fig.~\ref{fig:10}(d)).

Analysis of the energy distribution of DLA electrons in case of \(1\,\mathrm{ns}\) and \(3\,\mathrm{ns}\) plasma profiles revealed only minor variations. Specifically, the effective temperature ranged from \(8.4\,\mathrm{MeV}\) (\(1\,\mathrm{ns}\)) to \(11\,\mathrm{MeV}\) (\(3\,\mathrm{ns}\)), with total charges of \(256\,\mathrm{nC}\) and \(224\,\mathrm{nC}\), respectively (see Table~I in~\cite{Rosmej.2025}). This consistency is further supported by the electron spectra presented in Fig.~\ref{fig:2}(a).

In contrast to electron data, a substantial difference in proton spectra was observed for targets with a thicker NCD layer, where the proton cutoff energy in some shots was even below \(10\,\mathrm{MeV}\). Since the key parameters governing TNSA are the mean energy (``temperature'') and the density of the hot electrons at the foil rear, i.e., the accelerating field is determined by \(E_x\propto\sqrt{n_eT_e}\) independent of the details of acceleration process~\cite{Passoni.2008}, optimal proton acceleration occurs when the laser channel, formed within the near-critical plasma layer, extends in close proximity to the high-density foil (Fig.~\ref{fig:10}(d)). Within this channel, DLA electrons remain tightly confined by strong quasi-static electric and magnetic fields~\cite{Pukhov.2003,Rosmej.2019}. At a distance beyond the laser channel (Fig.~\ref{fig:10}(b)), the electron beam begins to diverge due to the abrupt cessation of the pinching quasistatic electric field following the laser depletion, coupled with an insufficiently strong quasi-static magnetic field to maintain beam confinement. This divergence reduces the hot-electron density at the rear surface of the foil, consequently degrading the efficiency of the subsequent proton acceleration.

When considering enhanced proton acceleration, the laser interaction with both the foam and foil layers must be taken into account. As already experimentally observed~\cite{Prencipe.2021} and theoretically predicted for a few 10s of fs laser pulses~\cite{Pazzaglia.2020, Maffini.2023, Maffini.2026}, even in the ps-scale laser pulses considered in this work an optimum is expected. The main differences between modeling the interaction of 10s of fs and sub-ps laser pulses with NCD plasma lie in the fact that, in the former case, the ions are assumed to be frozen, and the length of the channel along which the laser propagates in a strongly self-focused state is very short~\cite{Maffini.2026}. This explains the high sensitivity of proton acceleration to foam thickness in the case of DLT~\cite{Prencipe.2021}. The situation is different for a sub-ps pulse, where the ion motion influences the acceleration process, and the length of the ion channel, within which the laser pulse amplitude increases threefold, exceeds \(100\,\mu\mathrm{m}\) (see Fig.~\ref{fig:6}, \(ct = 440\,\mu\mathrm{m}\)).

Nevertheless, the models developed for the fs-regime can serve as a guide for delineating the processes at play, namely, the role of laser interaction with a foil at the rear side of the target.  The existence of the optimum foam layer thickness that ensures highly efficient conversion of laser energy into proton beam energy is relatable to the counterbalance between the effective direct laser acceleration of electrons in the NCD plasma and the sheath field formation due to interaction of the self-focused laser pulse with a foil.

The optimized foam thickness also depends on the laser energy and intensity; these determine the length of the self-focused laser channel in the NCD plasma, within which electrons undergo efficient direct laser acceleration. Consequently, the interaction conditions required to trigger an enhanced TNSA driven at the PHELIX facility may differ from those of other laser systems. Furthermore, the initial foam density is a critical parameter; it must ensure that the laser pulse propagates efficiently through the plasma profile, including the shock region and the NCD part where DLA electrons are generated, and reaches the foam-foil interface, a condition met by using near-critical density foams. Consequently, the sheath-driving DLA electrons remain tightly confined within the channel by strong quasi-static fields, thereby maximizing their contribution to the acceleration process in the high-energy region of the proton spectrum.

\section{Summary}

We investigated proton acceleration driven by the interaction of a sub-picosecond laser pulse at relativistic intensities of \(\sim 10^{19}\,\mathrm{W/cm^2}\) and \(55\pm2\,\mathrm{J}\) energy on target with a pre-ionized, submillimeter-long foam backed with a \(10\,\mu\mathrm{m}\) thick metal foil. The electron spectrum generated from the foam-foil target follows an exponential two-temperature distribution with \(T_{\mathrm{eff}}^{(1)}=7.8\,(\pm0.5)\,\mathrm{MeV}\text{--}9.3\,(\pm0.3)\,\mathrm{MeV}\) for electrons with energies between \(1.5\) and \(20\,\mathrm{MeV}\) and \(T_{\mathrm{eff}}^{(2)}=15.5\,(\pm0.75)\,\mathrm{MeV}\text{--}18.9\,(\pm0.7)\,\mathrm{MeV}\) for electrons \(>20\,\mathrm{MeV}\). This is significantly higher than the value of \(1.3\text{--}1.5\,\mathrm{MeV}\) determined from the electron spectra for the case of a bare foil irradiated at high laser contrast.

This enhancement is attributed to direct laser acceleration (DLA) of electrons within a large-scale, near-critical density plasma. This plasma was produced by irradiating \(2\,\mathrm{mg/cm^3}\) CHO and CNF foams with a well-controlled nanosecond pre-pulse before the arrival
of the relativistic main pulse at an intensity of \(\sim10^{19}\,\mathrm{W/cm^2}\). For electron energies exceeding the ponderomotive energy of \(1.5\,\mathrm{MeV}\), the electron fluence along the laser axis was measured at \(140\,\mathrm{nC\cdot sr^{-1}}\) for the foam-foil target---two orders of magnitude higher than the \(1.3\,\mathrm{nC\cdot sr^{-1}}\) recorded for the bare foil.

Regarding proton acceleration, the foam-foil configuration yielded a 1.5-fold increase in the proton cut-off energy compared to foil-only shots. Furthermore, a significant difference was observed in the energy distributions: the proton spectrum (\(7\text{--}20\,\mathrm{MeV}\)) for the foam-foil target exhibits a relatively flat profile, characterized by a \(T_{\mathrm{eff}}=13\,\mathrm{MeV}\), whereas the bare foil yielded a much steeper distribution with a \(T_{\mathrm{eff}}=4.7\,\mathrm{MeV}\).

This effect was confirmed by three independent diagnostic methods using magnetic spectrometers, RCF stack, and nuclear activation of probes, which were used simultaneously and was consistently observed across numerous experimental campaigns at the PHELIX facility (GSI Darmstadt) utilizing both CHO and CNF foams. Notably, experiments with foams demonstrated a shot-to-shot stability of \((75-85)\%\) regarding proton beam parameters.

Three-dimensional particle-in-cell (PIC) simulations show the significant role played by the foam and foil components of the target in TNSA. The foam, converted into near-critical density (NCD) plasma, acts as a medium in which a relativistic laser pulse undergoes self-focusing and triggers a high-current beam of DLA electrons; these electrons are responsible for high temperature proton energy distribution and an increased proton cut-off energy. Conversely, the foil at the rear of the foam contributes to the generation of the low and intermediate energy parts of the spectrum. This contribution can be significantly enhanced by selecting a plasma profile that establishes a balance between efficient DLA in the NCD plasma and the formation of the additional sheath field resulting from the interaction of the intense, self-focused laser pulse with the foil. This promises a further improvement in the conversion efficiency of proton generation through the application of foams.

TNSA driven by high-current, super-ponderomotive DLA electrons provides an
efficient route to proton acceleration with high-energy, petawatt-class laser
systems, when the plasma profile is appropriately tailored to the foam
structure and laser pulse parameters. This approach also remains effective in
the case of an imperfect laser intensity profile with pronounced hot spots. We
have experimentally demonstrated that the use of a foam--foil target enables
smoother laser energy deposition on the target, which is important for
laser-driven inertial confinement fusion.

\begin{acknowledgments}
We acknowledge the PHELIX team for supporting the experiments performed in 2021 and 2023 in the framework of FAIR Phase-0 at PHELIX laser facility of GSI Helmholtzzentrum für Schwerionenforschung GmbH in Darmstadt, Germany.

The authors also gratefully acknowledge the Gauss Centre for Supercomputing e.V. (GCS) for funding this project by providing computing time through the John von Neumann Institute for Computing (NIC) on the GCS supercomputer JUWELS in Jülich, Germany and support provided by the BMFTR project 05P24PF1 ``Numerische und theoretische Untersuchung von `Super Charge' TNSA und seine Anwendung für die Kernphysik- und Plasmaphysikforschung bei FAIR''. We gratefully acknowledge the support provided by VARIORADIANT GbR during the experiment.

\end{acknowledgments}


\bibliography{apssamp}

@book{Atzeni.2004,
 author = {Atzeni, Stefano and Meyer-ter-Vehn, J{\"u}rgen},
 year = {2004},
 title = {The physics of inertial fusion: Beam plasma interaction, hydrodynamics, hot dense matter},
 address = {Oxford and New York},
 volume = {125},
 publisher = {{Clarendon Press} and {Oxford University Press}},
 isbn = {9780198562641},
 series = {International series of monographs on physics}
}

@article{Bagnoud.2010,
 author = {Bagnoud, V. and Aurand, B. and Blazevic, A. and Borneis, S. and Bruske, C. and Ecker, B. and Eisenbarth, U. and Fils, J. and Frank, A. and Gaul, E. and Goette, S. and Haefner, C. and Hahn, T. and Harres, K. and Heuck, H.-M. and Hochhaus, D. and Hoffmann, D. H. H. and Javorkov{\'a}, D. and Kluge, H.-J. and Kuehl, T. and Kunzer, S. and Kreutz, M. and Merz-Mantwill, T. and Neumayer, P. and Onkels, E. and Reemts, D. and Rosmej, O. and Roth, M. and Stoehlker, T. and Tauschwitz, A. and Zielbauer, B. and Zimmer, D. and Witte, K.},
 year = {2010},
 title = {Commissioning and early experiments of the PHELIX facility},
 pages = {137--150},
 volume = {100},
 number = {1},
 issn = {0946-2171},
 journal = {Applied Physics B},
 doi = {10.1007/s00340-009-3855-7}
}

@article{BaillyGrandvaux.2025,
 author = {Bailly-Grandvaux, M. and Bola{\~n}os, S. and Kim, J. and Saret, J. and McGuffey, C. and Bhutwala, K. and Nilson, P. M. and Filkins, T. and Theobald, W. and Haid, A. and Ivancic, S. and Beg, F. N.},
 year = {2025},
 title = {Creation and characterization of warm dense matter isochorically heated by an intense laser-driven proton beam to temperatures exceeding 100 eV},
 volume = {8},
 number = {1},
 journal = {Communications Physics},
 doi = {10.1038/s42005-025-02206-x}
}

@article{Bin.2018,
 author = {Bin, J. H. and Yeung, M. and Gong, Z. and Wang, H. Y. and Kreuzer, C. and Zhou, M. L. and Streeter, M. J. V. and Foster, P. S. and Cousens, S. and Dromey, B. and Meyer-Ter-Vehn, J. and Zepf, M. and Schreiber, J.},
 year = {2018},
 title = {Enhanced Laser-Driven Ion Acceleration by Superponderomotive Electrons Generated from Near-Critical-Density Plasma},
 pages = {074801},
 volume = {120},
 number = {7},
 journal = {Physical review letters},
 doi = {10.1103/PhysRevLett.120.074801}
}

@article{Bonnet.2013,
 author = {Bonnet, T. and Comet, M. and Denis-Petit, D. and Gobet, F. and Hannachi, F. and Tarisien, M. and Versteegen, M. and Al{\'e}onard, M. M.},
 year = {2013},
 title = {Response functions of imaging plates to photons, electrons and 4He particles},
 pages = {103510},
 volume = {84},
 number = {10},
 journal = {The Review of scientific instruments},
 doi = {10.1063/1.4826084}
}

@article{Borisenko.2007,
 author = {Borisenko, N. G. and Khalenkov, A. M. and Kmetik, V. and Limpouch, J. and Merkuliev, Yu. A. and Pimenov, V. G.},
 year = {2007},
 title = {Plastic Aerogel Targets and Optical Transparency of Undercritical Microheterogeneous Plasma},
 pages = {655--664},
 volume = {51},
 number = {4},
 issn = {1536-1055},
 journal = {Fusion Science and Technology},
 doi = {10.13182/FST07-A1460}
}

@article{Chen.2019,
 author = {Chen, S. N. and Negoita, F. and Spohr, K. and d'Humi{\`e}res, E. and Pomerantz, I. and Fuchs, J.},
 year = {2019},
 title = {Extreme brightness laser-based neutron pulses as a pathway for investigating nucleosynthesis in the laboratory},
 volume = {4},
 number = {5},
 issn = {2468-2047},
 journal = {Matter and Radiation at Extremes},
 doi = {10.1063/1.5081666}
}

@article{Ditmire.2023,
 author = {Ditmire, T. and Roth, M. and Patel, P. K. and Callahan, D. and Cheriaux, G. and Gibbon, P. and Hammond, D. and Hannasch, A. and Jarrott, L. C. and Schaumann, G. and Theobald, W. and Therrot, C. and Turianska, O. and Vaisseau, X. and Wasser, F. and Z{\"a}hter, S. and Zimmer, M. and Goldstein, W.},
 year = {2023},
 title = {Focused Energy, A New Approach Towards Inertial Fusion Energy},
 volume = {42},
 number = {2},
 journal = {Journal of Fusion Energy},
 doi = {10.1007/s10894-023-00363-x}
}

@article{Esirkepov.2004,
 author = {Esirkepov, T. and Borghesi, M. and Bulanov, S. V. and Mourou, G. and Tajima, T.},
 year = {2004},
 title = {Highly efficient relativistic-ion generation in the laser-piston regime},
 pages = {175003},
 volume = {92},
 number = {17},
 journal = {Physical review letters},
 doi = {10.1103/PhysRevLett.92.175003}
}

@article{Fernandez.2014,
 author = {Fern{\'a}ndez, J. C. and Albright, B. J. and Beg, F. N. and Foord, M. E. and Hegelich, B. M. and Honrubia, J. J. and Roth, M. and Stephens, R. B. and Yin, L.},
 year = {2014},
 title = {Fast ignition with laser-driven proton and ion beams},
 pages = {054006},
 volume = {54},
 number = {5},
 issn = {0029-5515},
 journal = {Nuclear Fusion},
 doi = {10.1088/0029-5515/54/5/054006}
}

@article{Gunther.2022,
 author = {G{\"u}nther, M. M. and Rosmej, O. N. and Tavana, P. and Gyrdymov, M. and Skobliakov, A. and Kantsyrev, A. and Z{\"a}hter, S. and Borisenko, N. G. and Pukhov, A. and Andreev, N. E.},
 year = {2022},
 title = {Forward-looking insights in laser-generated ultra-intense $\gamma$-ray and neutron sources for nuclear application and science},
 pages = {170},
 volume = {13},
 number = {1},
 journal = {Nature communications},
 doi = {10.1038/s41467-021-27694-7}
}

@article{Guskov.2011,
 author = {Gus'kov, S. Yu. and Limpouch, J. and Nicola{\"i}, Ph. and Tikhonchuk, V. T.},
 year = {2011},
 title = {Laser-supported ionization wave in under-dense gases and foams},
 volume = {18},
 number = {10},
 issn = {1070-664X},
 journal = {Physics of Plasmas},
 doi = {10.1063/1.3642615}
}

@article{Guskov.2024,
 author = {Gus'kov, S. Yu and Yakhin, R. A.},
 year = {2024},
 title = {Nonstationary laser-supported ionization wave in layer of porous substance with subcritical density},
 volume = {9},
 number = {1},
 issn = {2468-2047},
 journal = {Matter and Radiation at Extremes},
 doi = {10.1063/5.0157904}
}

@article{Guskov.2026,
 author = {Gus'kov, S. Yu. and Doskoch, I. Ya. and Yakhin, R. A.},
 year = {2026},
 title = {Influence of hydrodynamic instabilities on implosion of direct-drive ICF target with compound ablator containing a low-density component},
 issn = {1071-2836},
 journal = {Journal of Russian Laser Research},
 doi = {10.1007/s10946-025-10275-0}
}

@article{Gyrdymov.2026,
 author = {Gyrdymov, Mikhail and Bukharskii, Nikolai and Fabian, Vratislav and H{\"a}fner, Michael and Karoon, Pharewa and Borisenko, Nataliya G. and Cikhardt, Jakub and Z{\"a}hter, Sero and Korneev, Philipp and Jacoby, Joachim and Andreev, Nikolay E. and Rosmej, Olga N.},
 year = {2026},
 title = {Ultra-intense pulsed source of ionizing radiation based on direct laser acceleration of electrons for studying the FLASH effect},
 pages = {7164},
 volume = {16},
 number = {1},
 journal = {Scientific reports},
 doi = {10.1038/s41598-026-40281-4}
}

@article{Hatchett.2000,
 author = {Hatchett, Stephen P. and Brown, Curtis G. and Cowan, Thomas E. and Henry, Eugene A. and Johnson, Joy S. and Key, Michael H. and Koch, Jeffrey A. and Langdon, A. Bruce and Lasinski, Barbara F. and Lee, Richard W. and Mackinnon, Andrew J. and Pennington, Deanna M. and Perry, Michael D. and Phillips, Thomas W. and Roth, Markus and Sangster, T. Craig and Singh, Mike S. and Snavely, Richard A. and Stoyer, Mark A. and Wilks, Scott C. and Yasuike, Kazuhito},
 year = {2000},
 title = {Electron, photon, and ion beams from the relativistic interaction of Petawatt laser pulses with solid targets},
 pages = {2076--2082},
 volume = {7},
 number = {5},
 issn = {1070-664X},
 journal = {Physics of Plasmas},
 doi = {10.1063/1.874030}
}

@article{Khalenkov.2006,
 author = {Khalenkov, A. M. and Borisenko, N. G. and KONDRASHOV, V. N. and MERKULIEV, Yu.A. and Limpouch, J. and Pimenov, V. G.},
 year = {2006},
 title = {Experience of micro-heterogeneous target fabrication to study energy transport in plasma near critical density},
 pages = {283--290},
 volume = {24},
 number = {2},
 issn = {0263-0346},
 journal = {Laser and Particle Beams},
 doi = {10.1017/S0263034606060435}
}

@article{Kochetkov.2022,
 author = {Kochetkov, Iu V. and Bukharskii, N. D. and Ehret, M. and Abe, Y. and Law, K. F. F. and Ospina-Bohorquez, V. and Santos, J. J. and Fujioka, S. and Schaumann, G. and Zielbauer, B. and Kuznetsov, A. and Korneev, Ph},
 year = {2022},
 title = {Neural network analysis of quasistationary magnetic fields in microcoils driven by short laser pulses},
 pages = {13734},
 volume = {12},
 number = {1},
 journal = {Scientific reports},
 doi = {10.1038/s41598-022-17202-2}
}

@article{Ma.2007,
 author = {Ma, Wenjun and Song, Li and Yang, Rong and Zhang, Taihua and Zhao, Yuanchun and Sun, Lianfeng and Ren, Yan and Liu, Dongfang and Liu, Lifeng and Shen, Jun and Zhang, Zhengxing and Xiang, Yanjuan and Zhou, Weiya and Xie, Sishen},
 year = {2007},
 title = {Directly synthesized strong, highly conducting, transparent single-walled carbon nanotube films},
 pages = {2307--2311},
 volume = {7},
 number = {8},
 issn = {1530-6984},
 journal = {Nano letters},
 doi = {10.1021/nl070915c}
}

@article{Ma.2019,
 author = {Ma, W. J. and Kim, I. Jong and Yu, J. Q. and Choi, Il Woo and Singh, P. K. and Lee, Hwang Woon and Sung, Jae Hee and Lee, Seong Ku and Lin, C. and Liao, Q. and Zhu, J. G. and Lu, H. Y. and Liu, B. and Wang, H. Y. and Xu, R. F. and He, X. T. and Chen, J. E. and Zepf, M. and Schreiber, J. and Yan, X. Q. and Nam, Chang Hee},
 year = {2019},
 title = {Laser Acceleration of Highly Energetic Carbon Ions Using a Double-Layer Target Composed of Slightly Underdense Plasma and Ultrathin Foil},
 pages = {014803},
 volume = {122},
 number = {1},
 journal = {Physical review letters},
 doi = {10.1103/PhysRevLett.122.014803}
}

@article{Macchi.2009,
 author = {Macchi, Andrea and Veghini, Silvia and Pegoraro, Francesco},
 year = {2009},
 title = {``Light sail''acceleration reexamined},
 pages = {085003},
 volume = {103},
 number = {8},
 journal = {Physical review letters},
 doi = {10.1103/PhysRevLett.103.085003}
}

@article{Maffini.2023,
 author = {Maffini, Alessandro and Mirani, Francesco and Galbiati, Marta and Ambrogioni, Kevin and Gatti, Francesco and {Galli De Magistris}, Maria Sole and Vavassori, Davide and Orecchia, Davide and Dellasega, David and Russo, Valeria and Zavelani-Rossi, Margherita and Passoni, Matteo},
 year = {2023},
 title = {Towards compact laser-driven accelerators: exploring the potential of advanced double-layer targets},
 pages = {15},
 volume = {10},
 number = {1},
 issn = {2195-7045},
 journal = {EPJ techniques and instrumentation},
 doi = {10.1140/epjti/s40485-023-00102-8}
}

@article{Maffini.2026,
 author = {Maffini, Alessandro and Ambrogioni, Kevin and Dellasega, David and Galbiati, Marta and {Sole Galli de Magistris}, Maria and Gatti, Francesco and Iaccarino, Matteo and Mallimaci, Claudia and Mirani, Francesco and Orecchia, Davide and Russo, Valeria and Vavassori, Davide and Passoni, Matteo},
 year = {2026},
 title = {Nanofoam in action: a versatile tool for laser-plasma interaction experiments},
 pages = {035007},
 volume = {68},
 number = {3},
 issn = {0741-3335},
 journal = {Plasma Physics and Controlled Fusion},
 doi = {10.1088/1361-6587/ae44c8}
}

@article{Major.2024,
 author = {Major, Zs. and Eisenbarth, U. and Zielbauer, B. and Brabetz, C. and Ohland, J. B. and Zobus, Y. and Roeder, S. and Reemts, D. and Kunzer, S. and G{\"o}tte, S. and Neidherr, D. and Hornung, J. and Kewes, P. and Schumacher, D. and Beck, D. and Hesselbach, P. and Malki, M. and Neumayer, P. and Weyrich, K. and Tauschwitz, A. and Bagnoud, V.},
 year = {2024},
 title = {High-energy laser facility PHELIX at GSI: latest advances and extended capabilities},
 volume = {12},
 issn = {2095-4719},
 journal = {High Power Laser Science and Engineering},
 doi = {10.1017/hpl.2024.17}
}

@article{Margarone.2015,
 author = {Margarone, D. and Kim, I. J. and Psikal, J. and Kaufman, J. and Mocek, T. and Choi, I. W. and Stolcova, L. and Proska, J. and Choukourov, A. and Melnichuk, I. and Klimo, O. and Limpouch, J. and Sung, J. H. and Lee, S. K. and Korn, G. and Jeong, T. M.},
 year = {2015},
 title = {Laser-driven high-energy proton beam with homogeneous spatial profile from a nanosphere target},
 volume = {18},
 number = {7},
 journal = {Physical Review Special Topics - Accelerators and Beams},
 doi = {10.1103/PhysRevSTAB.18.071304}
}

@article{Mora.1979,
 author = {Mora, Patrick and Pellat, R.},
 year = {1979},
 title = {Self-similar expansion of a plasma into a vacuum},
 pages = {2300--2304},
 volume = {22},
 number = {12},
 issn = {0031-9171},
 journal = {The Physics of Fluids},
 doi = {10.1063/1.862541}
}

@article{Mora.2003,
 author = {Mora, P.},
 year = {2003},
 title = {Plasma expansion into a vacuum},
 pages = {185002},
 volume = {90},
 number = {18},
 journal = {Physical review letters},
 doi = {10.1103/PhysRevLett.90.185002}
}

@article{Passoni.2008,
 author = {Passoni, M. and Lontano, M.},
 year = {2008},
 title = {Theory of light-ion acceleration driven by a strong charge separation},
 pages = {115001},
 volume = {101},
 number = {11},
 journal = {Physical review letters},
 doi = {10.1103/PhysRevLett.101.115001}
}

@article{Passoni.2014,
 author = {Passoni, M. and Zani, A. and Sgattoni, A. and Dellasega, D. and Macchi, A. and Prencipe, I. and Floquet, V. and Martin, P. and Liseykina, T. V. and Ceccotti, T.},
 year = {2014},
 title = {Energetic ions at moderate laser intensities using foam-based multi-layered targets},
 pages = {045001},
 volume = {56},
 number = {4},
 issn = {0741-3335},
 journal = {Plasma Physics and Controlled Fusion},
 doi = {10.1088/0741-3335/56/4/045001}
}

@article{Passoni.2016,
 author = {Passoni, M. and Sgattoni, A. and Prencipe, I. and Fedeli, L. and Dellasega, D. and Cialfi, L. and Choi, Il Woo and Kim, I. Jong and Janulewicz, K. A. and Lee, Hwang Woon and Sung, Jae Hee and Lee, Seong Ku and Nam, Chang Hee},
 year = {2016},
 title = {Toward high-energy laser-driven ion beams: Nanostructured double-layer targets},
 volume = {19},
 number = {6},
 journal = {Physical Review Accelerators and Beams},
 doi = {10.1103/PhysRevAccelBeams.19.061301}
}

@article{Pazzaglia.2020,
 author = {Pazzaglia, Andrea and Fedeli, Luca and Formenti, Arianna and Maffini, Alessandro and Passoni, Matteo},
 year = {2020},
 title = {A theoretical model of laser-driven ion acceleration from near-critical double-layer targets},
 volume = {3},
 number = {1},
 journal = {Communications Physics},
 doi = {10.1038/s42005-020-00400-7}
}

@article{Ping.2010,
 author = {Ping, Y. and Correa, A. A. and Ogitsu, T. and Draeger, E. and Schwegler, E. and Ao, T. and Widmann, K. and Price, D. F. and Lee, E. and Tam, H. and Springer, P. T. and Hanson, D. and Koslow, I. and Prendergast, D. and Collins, G. and Ng, A.},
 year = {2010},
 title = {Warm dense matter created by isochoric laser heating},
 pages = {246--257},
 volume = {6},
 number = {2},
 issn = {15741818},
 journal = {High Energy Density Physics},
 doi = {10.1016/j.hedp.2009.12.009}
}

@article{Pomerantz.2014,
 author = {Pomerantz, I. and McCary, E. and Meadows, A. R. and Arefiev, A. and Bernstein, A. C. and Chester, C. and Cortez, J. and Donovan, M. E. and Dyer, G. and Gaul, E. W. and Hamilton, D. and Kuk, D. and Lestrade, A. C. and Wang, C. and Ditmire, T. and Hegelich, B. M.},
 year = {2014},
 title = {Ultrashort pulsed neutron source},
 pages = {184801},
 volume = {113},
 number = {18},
 journal = {Physical review letters},
 doi = {10.1103/PhysRevLett.113.184801}
}

@article{Prencipe.2021,
 author = {Prencipe, Irene and Metzkes-Ng, Josefine and Pazzaglia, Andrea and Bernert, Constantin and Dellasega, David and Fedeli, Luca and Formenti, Arianna and Garten, Marco and Kluge, Thomas and Kraft, Stephan and Garcia, Alejandro Laso and Maffini, Alessandro and Obst-Huebl, Lieselotte and Rehwald, Martin and Sobiella, Manfred and Zeil, Karl and Schramm, Ulrich and Cowan, Thomas E. and Passoni, Matteo},
 year = {2021},
 title = {Efficient laser-driven proton and bremsstrahlung generation from cluster-assembled foam targets},
 pages = {093015},
 volume = {23},
 number = {9},
 journal = {New Journal of Physics},
 doi = {10.1088/1367-2630/ac1fcd}
}

@article{Pugachev.2016,
 author = {Pugachev, L. P. and Andreev, N. E. and Levashov, P. R. and Rosmej, O. N.},
 year = {2016},
 title = {Acceleration of electrons under the action of petawatt-class laser pulses onto foam targets},
 pages = {88--93},
 volume = {829},
 issn = {01689002},
 journal = {Nuclear Instruments and Methods in Physics Research Section A: Accelerators, Spectrometers, Detectors and Associated Equipment},
 doi = {10.1016/j.nima.2016.02.053}
}

@article{Pugachev.2019,
 author = {Pugachev, L. P. and Andreev, N. E.},
 year = {2019},
 title = {Characterization of accelerated electrons generated in foams under the action of petawatt lasers},
 pages = {012080},
 volume = {1147},
 issn = {1742-6588},
 journal = {Journal of Physics: Conference Series},
 doi = {10.1088/1742-6596/1147/1/012080}
}

@article{Pukhov.1999,
 author = {Pukhov, A. and Sheng, Z.-M. and Meyer-Ter-Vehn, J.},
 year = {1999},
 title = {Particle acceleration in relativistic laser channels},
 pages = {2847--2854},
 volume = {6},
 number = {7},
 issn = {1070-664X},
 journal = {Physics of Plasmas},
 doi = {10.1063/1.873242}
}

@article{Pukhov.1999b,
 author = {Pukhov, A.},
 year = {1999},
 title = {Three-dimensional electromagnetic relativistic particle-in-cell code VLPL (Virtual Laser Plasma Lab)},
 pages = {425--433},
 volume = {61},
 number = {3},
 issn = {0022-3778},
 journal = {Journal of Plasma Physics},
 doi = {10.1017/S0022377899007515}
}

@article{Pukhov.2003,
 author = {Pukhov, Alexander},
 year = {2003},
 title = {Strong field interaction of laser radiation},
 pages = {47--101},
 volume = {66},
 number = {1},
 issn = {0034-4885},
 journal = {Reports on Progress in Physics},
 doi = {10.1088/0034-4885/66/1/202}
}

@article{Raffestin.2021,
 author = {Raffestin, D. and Lecherbourg, L. and Lantu{\'e}joul, I. and Vauzour, B. and Masson-Laborde, P. E. and Davoine, X. and Blanchot, N. and Dubois, J. L. and Vaisseau, X. and d'Humi{\`e}res, E. and Gremillet, L. and Duval, A. and Reverdin, Ch. and Rosse, B. and Boutoux, G. and Ducret, J. E. and Rousseaux, Ch. and Tikhonchuk, V. and Batani, D.},
 year = {2021},
 title = {Enhanced ion acceleration using the high-energy petawatt PETAL laser},
 volume = {6},
 number = {5},
 issn = {2468-2047},
 journal = {Matter and Radiation at Extremes},
 doi = {10.1063/5.0046679}
}

@article{Romagnani.2008,
 author = {Romagnani, L. and Borghesi, M. and Cecchetti, C. A. and Kar, S. and Antici, P. and Audebert, P. and Bandhoupadjay, S. and Ceccherini, F. and Cowan, T. and Fuchs, J. and Galimberti, M. and Gizzi, L. A. and Grismayer, T. and Heathcote, R. and Jung, R. and Liseykina, T. V. and Macchi, A. and Mora, P. and Neely, D. and Notley, M. and Osterholtz, J. and Pipahl, C. A. and Pretzler, G. and Schiavi, A. and Schurtz, G. and Toncian, T. and Wilson, P. A. and Willi, O.},
 year = {2008},
 title = {Proton probing measurement of electric and magnetic fields generated by ns and ps laser-matter interactions},
 pages = {241--248},
 volume = {26},
 number = {2},
 issn = {0263-0346},
 journal = {Laser and Particle Beams},
 doi = {10.1017/S0263034608000281}
}

@article{Rosmej.2019,
 author = {Rosmej, O. N. and Andreev, N. E. and Zaehter, S. and Zahn, N. and Christ, P. and Borm, B. and Radon, T. and Sokolov, A. and Pugachev, L. P. and Khaghani, D. and Horst, F. and Borisenko, N. G. and Sklizkov, G. and Pimenov, V. G.},
 year = {2019},
 title = {Interaction of relativistically intense laser pulses with long-scale near critical plasmas for optimization of laser based sources of MeV electrons and gamma-rays},
 pages = {043044},
 volume = {21},
 number = {4},
 journal = {New Journal of Physics},
 doi = {10.1088/1367-2630/ab1047}
}

@article{Rosmej.2020,
 author = {Rosmej, O. N. and Gyrdymov, M. and G{\"u}nther, M. M. and Andreev, N. E. and Tavana, P. and Neumayer, P. and Z{\"a}hter, S. and Zahn, N. and Popov, V. S. and Borisenko, N. G. and Kantsyrev, A. and Skobliakov, A. and Panyushkin, V. and Bogdanov, A. and Consoli, F. and Shen, X. F. and Pukhov, A.},
 year = {2020},
 title = {High-current laser-driven beams of relativistic electrons for high energy density research},
 pages = {115024},
 volume = {62},
 number = {11},
 issn = {0741-3335},
 journal = {Plasma Physics and Controlled Fusion},
 doi = {10.1088/1361-6587/abb24e}
}

@article{Rosmej.2025,
 author = {Rosmej, Olga N. and Gyrdymov, Mikhail and Andreev, Nikolay E. and Tavana, Parysatis and Popov, Vyacheslav and Borisenko, Nataliya G. and Gromov, Alexandr I. and Gus'kov, Sergey Yu. and Yakhin, Rafael and Vegunova, Galina A. and Bukharskii, Nikolai and Korneev, Philipp and Cikhardt, Jakub and Z{\"a}hter, Sero and Busch, Sebastian and Jacoby, Joachim and Pimenov, Vladimir G. and Spielmann, Christian and Pukhov, Alexander},
 year = {2025},
 title = {Advanced plasma target from pre-ionized low-density foam for effective and robust direct laser acceleration of electrons},
 volume = {13},
 issn = {2095-4719},
 journal = {High Power Laser Science and Engineering},
 doi = {10.1017/hpl.2024.85}
}

@article{Schaeffer.2023,
 author = {Schaeffer, Derek B. and Bott, Archie F. A. and Borghesi, Marco and Flippo, Kirk A. and Fox, William and Fuchs, Julien and Li, Chikang and S{\'e}guin, Fredrick H. and Park, Hye-Sook and Tzeferacos, Petros and Willingale, Louise},
 year = {2023},
 title = {Proton imaging of high-energy-density laboratory plasmas},
 volume = {95},
 number = {4},
 issn = {0034-6861},
 journal = {Reviews of Modern Physics},
 doi = {10.1103/RevModPhys.95.045007}
}

@article{Shen.2017,
 author = {Shen, X. F. and Qiao, B. and Zhang, H. and Kar, S. and Zhou, C. T. and Chang, H. X. and Borghesi, M. and He, X. T.},
 year = {2017},
 title = {Achieving Stable Radiation Pressure Acceleration of Heavy Ions via Successive Electron Replenishment from Ionization of a High-Z Material Coating},
 pages = {204802},
 volume = {118},
 number = {20},
 journal = {Physical review letters},
 doi = {10.1103/PhysRevLett.118.204802}
}

@article{Shou.2023,
 author = {Shou, Yinren and Wang, Pengjie and Lee, Seong Geun and Rhee, Yong Joo and Lee, Hwang Woon and Yoon, Jin Woo and Sung, Jae Hee and Lee, Seong Ku and Pan, Zhuo and Kong, Defeng and Mei, Zhusong and Liu, Jianbo and Xu, Shirui and Deng, Zhigang and Zhou, Weimin and Tajima, Toshiki and Choi, Il Woo and Yan, Xueqing and Nam, Chang Hee and Ma, Wenjun},
 year = {2023},
 title = {Brilliant femtosecond-laser-driven hard X-ray flashes from carbon nanotube plasma},
 pages = {137--142},
 volume = {17},
 number = {2},
 issn = {1749-4885},
 journal = {Nature Photonics},
 doi = {10.1038/s41566-022-01114-8}
}

@article{Tabak.1990,
 author = {Tabak, M. and Munro, D. H. and Lindl, J. D.},
 year = {1990},
 title = {Hydrodynamic stability and the direct drive approach to laser fusion},
 pages = {1007--1014},
 volume = {2},
 number = {5},
 issn = {0899-8221},
 journal = {Physics of Fluids B: Plasma Physics},
 doi = {10.1063/1.859274}
}

@article{Willingale.2009,
 author = {Willingale, L. and Nagel, S. R. and Thomas, A. G. R. and Bellei, C. and Clarke, R. J. and Dangor, A. E. and Heathcote, R. and Kaluza, M. C. and Kamperidis, C. and Kneip, S. and Krushelnick, K. and Lopes, N. and Mangles, S. P. D. and Nazarov, W. and Nilson, P. M. and Najmudin, Z.},
 year = {2009},
 title = {Characterization of high-intensity laser propagation in the relativistic transparent regime through measurements of energetic proton beams},
 pages = {125002},
 volume = {102},
 number = {12},
 journal = {Physical review letters},
 doi = {10.1103/PhysRevLett.102.125002}
}

@article{Yang.2004,
 author = {Yang, J. M. and McKenna, P. and Ledingham, K. W. D. and McCanny, T. and Shimizu, S. and Robson, L. and Clarke, R. J. and Neely, D. and Norreys, P. A. and Wei, M.-S. and Krushelnick, K. and Nilson, P. and Mangles, S. P. D. and Singhal, R. P.},
 year = {2004},
 title = {Nuclear reactions in copper induced by protons from a petawatt laser-foil interaction},
 pages = {675--677},
 volume = {84},
 number = {5},
 issn = {0003-6951},
 journal = {Applied Physics Letters},
 doi = {10.1063/1.1645314}
}

@article{Yin.2011,
 author = {Yin, L. and Albright, B. J. and Bowers, K. J. and Jung, D. and Fern{\'a}ndez, J. C. and Hegelich, B. M.},
 year = {2011},
 title = {Three-dimensional dynamics of breakout afterburner ion acceleration using high-contrast short-pulse laser and nanoscale targets},
 pages = {045003},
 volume = {107},
 number = {4},
 journal = {Physical review letters},
 doi = {10.1103/PhysRevLett.107.045003}
}

@article{Ziegler.2024,
 author = {Ziegler, Tim and G{\"o}thel, Ilja and Assenbaum, Stefan and Bernert, Constantin and Brack, Florian-Emanuel and Cowan, Thomas E. and Dover, Nicholas P. and Gaus, Lennart and Kluge, Thomas and Kraft, Stephan and Kroll, Florian and Metzkes-Ng, Josefine and Nishiuchi, Mamiko and Prencipe, Irene and P{\"u}schel, Thomas and Rehwald, Martin and Reimold, Marvin and Schlenvoigt, Hans-Peter and Umlandt, Marvin E. P. and Vescovi, Milenko and Schramm, Ulrich and Zeil, Karl},
 year = {2024},
 title = {Laser-driven high-energy proton beams from cascaded acceleration regimes},
 pages = {1211--1216},
 volume = {20},
 number = {7},
 issn = {1745-2473},
 journal = {Nature Physics},
 doi = {10.1038/s41567-024-02505-0}
}

@article{schollmeier2014improved,
  title={Improved spectral data unfolding for radiochromic film imaging spectroscopy of laser-accelerated proton beams},
  author={Schollmeier, Marius and Geissel, Matthias and Sefkow, Adam B and Flippo, KA},
  journal={Review of Scientific Instruments},
  volume={85},
  number={4},
  year={2014},
  publisher={AIP Publishing}
}

\end{document}